\documentclass[preprint,12pt,authoryear]{elsarticle}

\usepackage{amsmath,amssymb,amsthm,bm}
\usepackage{booktabs,graphicx,multirow}
\usepackage[section]{placeins}
\usepackage[margin=1in]{geometry}
\usepackage[colorlinks=true,citecolor=blue!60!black,linkcolor=blue!60!black,urlcolor=blue!60!black]{hyperref}

\journal{Journal of Multivariate Analysis}

\newcommand{\E}{\mathbb{E}}
\newcommand{\Prob}{\mathbb{P}}
\newcommand{\Var}{\mathbb{V}\mathrm{ar}}
\newcommand{\Cov}{\mathbb{C}\mathrm{ov}}
\newcommand{\Cum}{\mathbb{C}\mathrm{um}}
\newcommand{\I}{\mathbb{I}}
\newcommand{\R}{\mathbb{R}}
\newcommand{\tr}{\operatorname{tr}}
\newcommand{\lmin}{\lambda_{\min}}
\newcommand{\cE}{\mathcal{E}}
\newcommand{\eX}{\varepsilon^{X}}
\newcommand{\eY}{\varepsilon^{Y}}
\newcommand{\WX}{W^{X}}
\newcommand{\WY}{W^{Y}}
\newcommand{\tW}{\widetilde{W}}
\newcommand{\vn}{v_{n,m}}
\newcommand{\vnz}{v_{n,m,0}}
\newcommand{\hvnz}{\widehat{v}_{n,m,0}}
\newcommand{\Dl}{\Delta^{\top}\Delta}
\newcommand{\dto}{\xrightarrow{\;\mathcal D\;}}

\newtheorem{theorem}{Theorem}
\newtheorem{proposition}{Proposition}
\newtheorem{corollary}{Corollary}
\newtheorem{lemma}{Lemma}
\theoremstyle{definition}
\newtheorem{remark}{Remark}
\newtheorem{example}{Example}

\begin{document}

\begin{frontmatter}

\title{Two-sample testing of high-dimensional means under sparse and unequal missing patterns}

\author{Shiv Kumar Yadav}
\address{Department of Mathematics, Indian Institute of Technology Bombay, India}

\begin{abstract}
We propose a test for the equality of two high-dimensional mean vectors when both samples contain missing observations. The test statistic is a sum, over coordinates, of $U$-statistics built only from observed pairs, where every sum is normalised by the number of observed pairs entering it rather than by the sample sizes. As a consequence the statistic is an exactly unbiased estimator of $\|\mu^X-\mu^Y\|_2^2$ conditionally on the missing pattern, it is invariant to a common location shift, and its null distribution does not depend on the (possibly different) missingness probabilities of the two samples. We show that normalising by sample sizes, the natural two-sample analogue of existing one-sample procedures, produces a non-vanishing bias under the null hypothesis whenever the two samples have different missingness rates, so that its size tends to one. The proposed statistic is standardised by its conditional variance given the observed missing pattern, for which we construct a ratio-consistent estimator. Asymptotic normality is established when the dimension grows proportionally with the sample sizes, under only finite $(2+\zeta)$th moments for some $\zeta>0$, non-identically distributed observations, unequal covariance matrices, weak dependence among coordinates described by geometric $\alpha$-mixing, and sparse missing patterns in which the observation probabilities may tend to one. We prove that the test has asymptotically correct size and is consistent, and a simulation study with heavy-tailed bilinear and random-coefficient autoregressive models confirms the theory. In an application to EEG recordings of $45$ control and $77$ alcoholic subjects with $p=128$ features and about $16\%$ of the trials missing, the proposed test agrees closely with its permutation calibration, while mean imputation followed by the Chen--Qin test produces a spurious rejection.
\end{abstract}


\end{frontmatter}

\section{Introduction}\label{sec:intro}

Comparing the mean vectors of two multivariate populations is one of the most basic problems of multivariate inference, with applications in genomics, finance, economics and biostatistics. Let $X_1,\dots,X_n\in\R^p$ and $Y_1,\dots,Y_m\in\R^p$ be two independent samples with means $\mu^X$ and $\mu^Y$. We wish to test
\begin{equation}\label{eq:hyp}
H_0:\ \mu^X=\mu^Y \qquad\text{against}\qquad H_1:\ \mu^X\neq\mu^Y .
\end{equation}
The classical solution is Hotelling's two-sample $T^2$ test. It is not defined when $p$ exceeds $n+m-2$, because the pooled sample covariance matrix is singular, and even when $p<n+m-2$ its power deteriorates as $p/(n+m)$ grows \citep{BaiSaranadasa1996}. This observation led to tests that replace the Mahalanobis distance by the Euclidean distance $\|\mu^X-\mu^Y\|_2^2$ \citep{BaiSaranadasa1996,ChenQin2010}, by diagonal standardisations \citep{SrivastavaDu2008,Srivastava2009,SrivastavaKatayamaKano2013}, or by robust and nonparametric alternatives \citep{WangPengLi2015}; see \citet{HuBai2016} for a review and \citet{PanZhou2011} for the behaviour of Hotelling's statistic in large dimensions. In particular, \citet{ChenQin2010} proposed the $U$-statistic
\[
T_{CQ}=\frac{\sum_{i\neq i'}X_i^{\top}X_{i'}}{n(n-1)}+\frac{\sum_{j\neq j'}Y_j^{\top}Y_{j'}}{m(m-1)}-2\,\frac{\sum_{i=1}^n\sum_{j=1}^m X_i^{\top}Y_j}{nm},
\]
which is unbiased for $\|\mu^X-\mu^Y\|_2^2$ and does not require the inversion of any covariance matrix.

All of these procedures assume that every coordinate of every observation is recorded. In practice data are frequently incomplete because of non-response, failing sensors, data corruption or storage limitations, and in high dimensions it is common that \emph{no} observation is fully observed even though only a small fraction of the entries is missing. In such cases complete-case analysis is impossible, and imputation distorts the variance of $U$-statistics. For the one-sample problem, \citet{Yin2021} proposed a test for a high-dimensional mean vector with missing observations by inserting the observation indicators into a Chen--Qin type statistic, normalised by $n(n-1)$. \citet{BhattacharjeeYadav2026} showed that this normalisation makes the expectation of the statistic depend on the missingness probabilities and requires them to be bounded away from one (a dense missing pattern), and that the martingale arguments behind it require finite fourth moments. They proposed instead to normalise each coordinate-wise sum by the number of observed pairs and to standardise by the conditional variance given the missing pattern. This yields a test that is valid for sparse missing patterns and under only $(2+\zeta)$th moments.

In this paper we develop the two-sample counterpart of that approach. The extension is not merely notational, because the two-sample problem raises an issue that is absent in the one-sample case. The common mean $\mu=\mu^X=\mu^Y$ under $H_0$ is \emph{unknown}, and the two samples will typically have \emph{different} missingness mechanisms (for instance, two laboratories, two sensor networks or two survey waves). We show in Proposition~\ref{prop:naive} that the direct two-sample analogue of the $n(n-1)$-normalisation estimates $\sum_k(\pi_k^X\mu_k^X-\pi_k^Y\mu_k^Y)^2$, where $\pi_k^X,\pi_k^Y$ are the observed proportions of the $k$th coordinate. Under $H_0$ this equals $\sum_k\mu_k^2(\pi_k^X-\pi_k^Y)^2$, which is of order $p$ and is not zero unless the two missingness rates coincide, while the standard deviation of the statistic is of order $p^{1/2}/n$. The size of such a test therefore tends to one. Mean imputation followed by the Chen--Qin test suffers from a related bias.

\paragraph{Contributions} The contributions of the paper are as follows.
\begin{enumerate}
\item We propose a two-sample statistic $U_{n,m}$, defined in \eqref{eq:Unm}, in which every coordinate-wise sum is divided by the number of observed pairs entering it. Conditionally on the missing pattern, $U_{n,m}$ is exactly unbiased for $\|\mu^X-\mu^Y\|_2^2$ and is invariant to a common shift of the two samples (Proposition~\ref{prop:unbiased}). Its null distribution therefore depends neither on the unknown common mean nor on the missingness probabilities. The statistic admits the transparent representation \eqref{eq:Urep} as a debiased squared distance between available-case means, and it can be computed in $O\{(n+m)p\}$ operations.
\item We establish asymptotic normality of $(U_{n,m}-\Dl)/\vn$, where $\vn^2$ is the conditional variance of $U_{n,m}$ given the missing pattern (Theorem~\ref{thm:clt}). The result requires only finite $(2+\zeta)$th moments, allows non-identically distributed observations, unequal covariance matrices $\Sigma^X\ne\Sigma^Y$, weak dependence among coordinates (geometric $\alpha$-mixing), and sparse missing patterns.
\item We construct a ratio-consistent estimator of the conditional null variance that uses only observed pairs and does not require knowledge of the common mean (Theorem~\ref{thm:var}). We then show that the resulting test has asymptotic size $\alpha$ and is consistent whenever $\Dl$ dominates $\{\tr(\Sigma^{X2})/n^2+\tr(\Sigma^{Y2})/m^2\}^{1/2}$ (Theorem~\ref{thm:test}).
\item We report an extensive simulation study with Gaussian, bilinear and random-coefficient autoregressive noise, three missing patterns and six $(n,m,p)$ configurations. The proposed test has empirical size between $0.040$ and $0.073$ in all $54$ null configurations. The naive-normalisation competitor has size close to one whenever the missingness rates of the two samples differ, and mean imputation followed by the Chen--Qin test is oversized in every configuration.
\item We apply the test to EEG data of alcoholic and control subjects from the UCI repository, in which entire trials are missing, so that the missing entries occur in blocks. The normal calibration of the proposed test agrees with a permutation calibration ($p=0.155$ and $0.142$), whereas the imputation-based test rejects $H_0$ in $51\%$ of random relabellings of the subjects.
\end{enumerate}

The paper is organised as follows. Section~\ref{sec:model} introduces the model, the test statistic and the assumptions. Section~\ref{sec:theory} contains the main results, and Section~\ref{sec:examples} gives examples to which the theory applies. Section~\ref{sec:sim} reports the simulation study, Section~\ref{sec:real} analyses the EEG data, and Section~\ref{sec:disc} concludes. All proofs are collected in Section~\ref{sec:proofs}.

\paragraph{Notation} For a matrix $A$, $\lmin(A)$ denotes its smallest eigenvalue and $\tr(A)$ its trace. $\I(\cdot)$ is the indicator function. For positive sequences, $a_n\lesssim b_n$ (equivalently $b_n\gtrsim a_n$) means $a_n\le Cb_n$ for a constant $C>0$ that does not depend on $n,m,p$, and $a_n\asymp b_n$ means $a_n\lesssim b_n\lesssim a_n$. $\Cum(Z_1,\dots,Z_r)$ denotes the joint cumulant of $Z_1,\dots,Z_r$ and $\Cum_r(Z)$ the $r$th cumulant of $Z$; a conditional version is indicated by $\mid\cE$.

\section{Model, test statistic and assumptions}\label{sec:model}

\subsection{Model}
Let
\[
X_i=\mu^X+\WX_i,\quad 1\le i\le n,\qquad\qquad Y_j=\mu^Y+\WY_j,\quad 1\le j\le m,
\]
where $\{\WX_i\}$ and $\{\WY_j\}$ are mutually independent collections of independent, but not necessarily identically distributed, random vectors in $\R^p$ with $\E(\WX_i)=\E(\WY_j)=0$, $\Var(\WX_i)=\Sigma^X=(\sigma^X_{k\ell})$ and $\Var(\WY_j)=\Sigma^Y=(\sigma^Y_{k\ell})$. The covariance matrices of the two populations may differ. We write $X_{ik},Y_{jk},\WX_{ik},\WY_{jk}$ for the $k$th coordinates, $\Delta=\mu^X-\mu^Y$ and $\delta_k=\mu^X_k-\mu^Y_k$.

The entry $X_{ik}$ is observed with probability $q^X_k$ and $Y_{jk}$ with probability $q^Y_k$. Define the observation indicators
\[
\eX_{ik}=\I(X_{ik}\text{ is observed}),\qquad \eY_{jk}=\I(Y_{jk}\text{ is observed}).
\]
We assume that the missingness is completely at random in the sense that $\cE=(\cE^X,\cE^Y)$, with $\cE^X=(\eX_{ik})$ and $\cE^Y=(\eY_{jk})$, is independent of $\{X_i\}$ and $\{Y_j\}$, and that the rows of $\cE^X$ and $\cE^Y$ are independent. The probabilities $q_k^X$ and $q_k^Y$ may depend on $k$ and may differ between the two samples. In addition, they may tend to one, so the missing pattern can be sparse.

\subsection{The test statistic}
For $1\le k,\ell\le p$ let
\[
c^X_k=\sum_{i=1}^n\eX_{ik},\quad c^Y_k=\sum_{j=1}^m\eY_{jk},\quad A^X_{k\ell}=\sum_{i=1}^n\eX_{ik}\eX_{i\ell},\quad A^Y_{k\ell}=\sum_{j=1}^m\eY_{jk}\eY_{j\ell},
\]
and
\[
g^X_k=\Big(\sum_{i\neq i'}\eX_{ik}\eX_{i'k}\Big)^{-1}=\{c^X_k(c^X_k-1)\}^{-1},\qquad g^Y_k=\{c^Y_k(c^Y_k-1)\}^{-1},\qquad h_k=(c^X_kc^Y_k)^{-1}.
\]
The proposed statistic is
\begin{equation}\label{eq:Unm}
\begin{split}
U_{n,m}&=\sum_{k=1}^p\frac{\sum_{i\neq i'}X_{ik}X_{i'k}\eX_{ik}\eX_{i'k}}{\sum_{i\neq i'}\eX_{ik}\eX_{i'k}}
+\sum_{k=1}^p\frac{\sum_{j\neq j'}Y_{jk}Y_{j'k}\eY_{jk}\eY_{j'k}}{\sum_{j\neq j'}\eY_{jk}\eY_{j'k}}\\
&\quad-2\sum_{k=1}^p\frac{\sum_{i=1}^n\sum_{j=1}^mX_{ik}Y_{jk}\eX_{ik}\eY_{jk}}{\sum_{i=1}^n\sum_{j=1}^m\eX_{ik}\eY_{jk}}
=:T^X_n+T^Y_m-2T^{X,Y}_{n,m}.
\end{split}
\end{equation}
Only products of observed entries appear in \eqref{eq:Unm}, so $U_{n,m}$ is computable from the incomplete data. When there are no missing values, $U_{n,m}$ reduces to the statistic $T_{CQ}$ of \citet{ChenQin2010}.

Let $\widehat\mu^X_k=(c_k^X)^{-1}\sum_i X_{ik}\eX_{ik}$ and $\widehat\mu^Y_k=(c_k^Y)^{-1}\sum_jY_{jk}\eY_{jk}$ be the available-case means, and let $s^{X2}_k$ and $s^{Y2}_k$ be the available-case sample variances with divisors $c^X_k-1$ and $c^Y_k-1$. Elementary algebra shows that the cross term factorises, $T^{X,Y}_{n,m}=\sum_k\widehat\mu^X_k\widehat\mu^Y_k$, and that
\begin{equation}\label{eq:Urep}
U_{n,m}=\sum_{k=1}^p\Big\{\big(\widehat\mu^X_k-\widehat\mu^Y_k\big)^2-\frac{s^{X2}_k}{c^X_k}-\frac{s^{Y2}_k}{c^Y_k}\Big\}.
\end{equation}
Thus $U_{n,m}$ is the squared Euclidean distance between the available-case means, corrected coordinate-wise for its bias. Representation \eqref{eq:Urep} gives an $O\{(n+m)p\}$ algorithm:
\begin{enumerate}
\item for each $k$ compute $c^X_k$, $S^X_{1k}=\sum_iX_{ik}\eX_{ik}$ and $S^X_{2k}=\sum_iX_{ik}^2\eX_{ik}$, and the analogous quantities for $Y$;
\item output $U_{n,m}=\sum_k\big\{(S^{X2}_{1k}-S^X_{2k})g^X_k+(S^{Y2}_{1k}-S^Y_{2k})g^Y_k-2S^X_{1k}S^Y_{1k}h_k\big\}$.
\end{enumerate}

\begin{proposition}\label{prop:unbiased}
Suppose $c^X_k\ge2$ and $c^Y_k\ge2$ for all $k$. Then:
\begin{enumerate}
\item[(i)] $\E(U_{n,m}\mid\cE)=\Dl$, irrespective of $\{q^X_k,q^Y_k\}$ and of $\mu^X,\mu^Y$ individually;
\item[(ii)] $U_{n,m}$ is invariant under the common shift $X_i\mapsto X_i+a$, $Y_j\mapsto Y_j+a$ for every $a\in\R^p$;
\item[(iii)] with $\Var(\cdot\mid\cE)$ the conditional variance,
\begin{align}
\vn^2:=\Var(U_{n,m}\mid\cE)
&=2\sum_{k,\ell=1}^p g^X_kg^X_\ell A^X_{k\ell}(A^X_{k\ell}-1)(\sigma^X_{k\ell})^2+2\sum_{k,\ell=1}^p g^Y_kg^Y_\ell A^Y_{k\ell}(A^Y_{k\ell}-1)(\sigma^Y_{k\ell})^2\nonumber\\
&\quad+4\sum_{k,\ell=1}^p h_kh_\ell A^X_{k\ell}A^Y_{k\ell}\,\sigma^X_{k\ell}\sigma^Y_{k\ell}
+4\sum_{k,\ell=1}^p\delta_k\delta_\ell\Big(\frac{A^X_{k\ell}\sigma^X_{k\ell}}{c^X_kc^X_\ell}+\frac{A^Y_{k\ell}\sigma^Y_{k\ell}}{c^Y_kc^Y_\ell}\Big).\label{eq:vnm}
\end{align}
\end{enumerate}
Under $H_0$ the last sum vanishes, and we denote the resulting null variance by $\vnz^2$.
\end{proposition}

The proof is given in Section~\ref{sec:proof-prop}. Note that $A^X_{k\ell}(A^X_{k\ell}-1)=\sum_{i\ne i'}\eX_{ik}\eX_{i\ell}\eX_{i'k}\eX_{i'\ell}$, so \eqref{eq:vnm} coincides with the expression obtained by expanding the sums in \eqref{eq:Unm}.

\subsection{Why the normalisation matters in the two-sample problem}

The two-sample analogue of the one-sample statistic of \citet{Yin2021} replaces each count-based normaliser in \eqref{eq:Unm} by the sample sizes:
\[
T^{N}_{n,m}=\frac{\sum_k\sum_{i\neq i'}X_{ik}X_{i'k}\eX_{ik}\eX_{i'k}}{n(n-1)}+\frac{\sum_k\sum_{j\neq j'}Y_{jk}Y_{j'k}\eY_{jk}\eY_{j'k}}{m(m-1)}-2\,\frac{\sum_k\sum_{i,j}X_{ik}Y_{jk}\eX_{ik}\eY_{jk}}{nm}.
\]
This is equivalent to applying the Chen--Qin statistic to the data in which every missing entry is replaced by zero.

\begin{proposition}\label{prop:naive}
Let $\pi^X_k=c^X_k/n$ and $\pi^Y_k=c^Y_k/m$. Then
\[
\E(T^N_{n,m}\mid\cE)=\sum_{k=1}^p\big(\pi^X_k\mu^X_k-\pi^Y_k\mu^Y_k\big)^2-\sum_{k=1}^p\Big\{\frac{\pi^X_k(1-\pi^X_k)}{n-1}(\mu^X_k)^2+\frac{\pi^Y_k(1-\pi^Y_k)}{m-1}(\mu^Y_k)^2\Big\}.
\]
In particular, under $H_0$ with common mean $\mu$, $\E(T^N_{n,m}\mid\cE)=B_N+O(n^{-1}\|\mu\|_2^2)$ with $B_N=\sum_k\mu_k^2(\pi^X_k-\pi^Y_k)^2$. This quantity is generally of order $p$, whereas, when the eigenvalues of $\Sigma^X,\Sigma^Y$ are bounded, $\Var(T^N_{n,m}\mid\cE)\lesssim p/n^2+B_N/n+\|\mu\|_2^2/n^3$. Consequently, any test that rejects for large values of $T^N_{n,m}$ standardised by a quantity of order $p^{1/2}/n$ has size tending to one whenever $B_N\big/\{p^{1/2}/n\}\to\infty$.
\end{proposition}

Proposition~\ref{prop:naive} identifies a failure mode specific to the two-sample problem. In the one-sample problem the hypothesised mean $\mu_0$ is known and the bias can be avoided by centring, whereas here the common mean is unknown. Even when the missingness rates are equal ($\pi^X_k=\pi^Y_k=\pi_k$), so that $T^N_{n,m}$ is approximately centred under $H_0$, it estimates the attenuated signal $\sum_k\pi_k^2\delta_k^2$ rather than $\Dl$, which reduces power. The statistic $U_{n,m}$ removes both problems. Its location invariance (Proposition~\ref{prop:unbiased}(ii)) is the two-sample counterpart of the property $\E(V_n)=\Dl$ of the one-sample statistic of \citet{BhattacharjeeYadav2026}.

\subsection{Assumptions}

Let $\lmin(\Sigma)=\min\{\lmin(\Sigma^X),\lmin(\Sigma^Y)\}$. A process $\{z_t\}$ is $\alpha$-mixing if
\[
\alpha(s):=\sup_t\sup_{A\in\mathcal F_{-\infty}^t,\,B\in\mathcal F_{t+s}^{\infty}}|\Prob(A\cap B)-\Prob(A)\Prob(B)|\to0 \quad(s\to\infty),
\]
where $\mathcal F_a^b$ is the $\sigma$-field generated by $\{z_t:a\le t\le b\}$, and it is geometrically $\alpha$-mixing if $\alpha(s)\le C\alpha^s$ for some $C>0$ and $\alpha\in(0,1)$. We impose the following assumptions.

\begin{description}
\item[(A1)] For each $1\le i\le n$ and $1\le j\le m$, the sequences $\{\WX_{ik}:k\ge1\}$ and $\{\WY_{jk}:k\ge1\}$ are geometrically $\alpha$-mixing with coefficients bounded by $\{\alpha^s:s\ge1\}$ for a common $\alpha\in(0,1)$.
\item[(A2)] For some $\zeta>0$,
\[
\sup_{n,m,p\ge1}\max_{i,j,k}\max\Big\{\E\big|\lmin(\Sigma)^{-1/2}\WX_{ik}\big|^{2+\zeta},\ \E\big|\lmin(\Sigma)^{-1/2}\WY_{jk}\big|^{2+\zeta}\Big\}<\infty .
\]
\item[(A3)] For every sequence $\{\eta_n\}$ satisfying
\begin{equation}\label{eq:eta}
\begin{split}
&\eta_n\to0,\quad \eta_nn^{1/(2+\zeta)}\to\infty,\quad \frac{(\log n)\,\eta_nn^{1/(2+\zeta)}}{n^{\min\{1/12,\,3\zeta/(4+2\zeta)\}}}\to0,\\
&n^{(2-3\zeta)/(8+4\zeta)}\lmin(\Sigma)^{1-\zeta/2}=O(1),
\end{split}
\end{equation}
we have, with $\tau_n=\eta_nn^{1/(2+\zeta)}\lmin(\Sigma)^{1/2}$,
\begin{equation}\label{eq:A3}
\begin{split}
&\frac{n^{3/4}\lmin(\Sigma)^{-2}}{np\,\eta_n^{\zeta}}\sum_{i=1}^n\sum_{k=1}^p\E\big\{|\WX_{ik}|^{2+\zeta}\I(|\WX_{ik}|>\tau_n)\big\}\\
&\quad+\frac{m^{3/4}\lmin(\Sigma)^{-2}}{mp\,\eta_m^{\zeta}}\sum_{j=1}^m\sum_{k=1}^p\E\big\{|\WY_{jk}|^{2+\zeta}\I(|\WY_{jk}|>\tau_m)\big\}=o(1).
\end{split}
\end{equation}
\item[(A4)] $p/n\to\theta\in(0,\infty)$ and $n/m\to\kappa\in(0,\infty)$.
\item[(A5)] There exist $\tilde\varrho\in(0,1)$ and $N\ge1$ such that, almost surely, for all $n,m\ge N$,
\[
\inf_{p\ge1}\min_{1\le k,\ell\le p}\min\Big\{n^{-1}A^X_{k\ell},\ m^{-1}A^Y_{k\ell}\Big\}>\tilde\varrho .
\]
\end{description}

\paragraph{Discussion of the assumptions}
Assumptions (A1)--(A3) and (A5) are imposed separately on each sample in the form used by \citet{BhattacharjeeYadav2026}, and we refer to that paper for a detailed discussion. Assumption (A1) allows weak dependence among the coordinates of each observation. Geometric $\alpha$-mixing is satisfied by many nonlinear time-series models, including GARCH-type, bilinear and random-coefficient autoregressive models \citep{CarrascoChen2002,FanYao2008,MeitzSaikkonen2008,Pham1986}. It guarantees exponential decay of the joint cumulants of bounded functions of $\{\WX_{ik}\}_k$ \citep[Lemma A.1]{BhattacharjeeBoseSrivastava2021}. Assumption (A2) requires only $(2+\zeta)$th moments, so the test is valid when the fourth moment is infinite, which rules out martingale-based arguments that need $\zeta\ge2$. Assumption (A3) controls the rate at which the truncated $(2+\zeta)$th moments vanish. Conditions of this type are standard when lower-order moment assumptions are used in high dimensions \citep{Jin2014,BhattacharjeeBose2016}. Since the same $\lmin(\Sigma)$ is used for both samples, (A2) implicitly requires the diagonal entries of $\Sigma^X$ and $\Sigma^Y$ to be of the same order. The covariance matrices themselves may be different. Assumption (A4) is the proportional regime, and the two sample sizes may be unbalanced.

Assumption (A5) is the key condition on the missing pattern. It requires that, in each sample, a non-vanishing fraction of the observations has both coordinates $k$ and $\ell$ observed, uniformly over pairs $(k,\ell)$. It \emph{does not} require the missingness probabilities to be bounded away from one, so it accommodates sparse patterns in which only a few entries are missing but no observation is complete. Assumption (A5) also does not require $q_k^X=q_k^Y$, which is precisely the case in which the naive normalisation fails (Proposition~\ref{prop:naive}).

\section{Main results}\label{sec:theory}

\subsection{Asymptotic normality}

\begin{theorem}\label{thm:clt}
Suppose Assumptions (A1)--(A5) hold. Then, almost surely with respect to $\cE$,
\[
\frac{U_{n,m}-\Dl}{\vn}\ \Big|\ \cE\ \dto\ \mathcal N(0,1),
\]
and consequently $(U_{n,m}-\Dl)/\vn\dto\mathcal N(0,1)$ unconditionally. In~particular, $U_{n,m}/\vnz\dto\mathcal N(0,1)$ under $H_0$.
\end{theorem}

Since $\vn$ adapts automatically to the size of $\Delta$, Theorem~\ref{thm:clt} covers the null hypothesis as well as fixed and local alternatives. Under Assumption (A5) the entries $g^X_k,g^Y_k,h_k$ are of exact order $n^{-2}$ and the ratios $A_{k\ell}/(c_kc_\ell)$ are of order $n^{-1}$, so the following corollary describes the scale of $U_{n,m}$.

\begin{corollary}\label{cor:scale}
Under Assumptions (A1)--(A5), almost surely,
\begin{gather*}
\vnz^2\asymp\frac{\tr(\Sigma^{X2})}{n^2}+\frac{\tr(\Sigma^{Y2})}{m^2}+\frac{\tr(\Sigma^X\Sigma^Y)}{nm},\\
\frac{\lmin(\Sigma)\,\Dl}{n}\lesssim\vn^2-\vnz^2\lesssim\frac{\lambda_{\max}(\Sigma)\,\Dl}{n},
\end{gather*}
where $\lambda_{\max}(\Sigma)=\max\{\lambda_{\max}(\Sigma^X),\lambda_{\max}(\Sigma^Y)\}$. If there are no missing values, then
\[
\vnz^2=\frac{2\tr(\Sigma^{X2})}{n(n-1)}+\frac{2\tr(\Sigma^{Y2})}{m(m-1)}+\frac{4\tr(\Sigma^X\Sigma^Y)}{nm},
\]
which is the variance of the statistic of \citet{ChenQin2010}.
\end{corollary}

\subsection{Estimation of the null variance}

The variance $\vnz^2$ depends on the unknown $\Sigma^X$ and $\Sigma^Y$. For the one-sample problem, \citet{BhattacharjeeYadav2026} estimate it by a $U$-statistic in $X_i-\mu_0$. In the two-sample problem the common mean is unknown, so we centre each coordinate at its available-case mean. Let
\[
Z^X_{ik}=(X_{ik}-\widehat\mu^X_k)\eX_{ik},\qquad \widetilde Z^X_{ik}=Z^X_{ik}\,\I\big(|Z^X_{ik}|<\eta_nn^{1/(2+\zeta)}\Upsilon_n\big),
\]
where $\{\eta_n\}$ satisfies \eqref{eq:eta} and $\Upsilon_n$ is a sequence with $\Upsilon_n^2\asymp\lmin(\Sigma)$. Define $\widetilde Z^Y_{jk}$ analogously with $(m,\eta_m,\Upsilon_m)$. With
\[
S^X_{k\ell}=\sum_{i=1}^n\widetilde Z^X_{ik}\widetilde Z^X_{i\ell},\qquad D^X_{k\ell}=\sum_{i=1}^n(\widetilde Z^X_{ik})^2(\widetilde Z^X_{i\ell})^2,
\]
and $S^Y_{k\ell}$, $D^Y_{k\ell}$ defined in the same way, our estimator is
\begin{equation}\label{eq:vhat}
\hvnz^2=2\sum_{k,\ell=1}^pg^X_kg^X_\ell\big\{(S^X_{k\ell})^2-D^X_{k\ell}\big\}+2\sum_{k,\ell=1}^pg^Y_kg^Y_\ell\big\{(S^Y_{k\ell})^2-D^Y_{k\ell}\big\}+4\sum_{k,\ell=1}^ph_kh_\ell\,S^X_{k\ell}S^Y_{k\ell}.
\end{equation}
Since $(S^X_{k\ell})^2-D^X_{k\ell}=\sum_{i\ne i'}\widetilde Z^X_{ik}\widetilde Z^X_{i\ell}\widetilde Z^X_{i'k}\widetilde Z^X_{i'\ell}$, the first two terms are $U$-statistic estimators of the corresponding terms in \eqref{eq:vnm}, so the squared diagonal summands that would bias a plug-in estimator are excluded. The third term is a product of two independent quantities and is therefore conditionally unbiased for $\sigma^X_{k\ell}\sigma^Y_{k\ell}$ up to the centring error. The estimator requires $O\{p^2(n+m)\}$ operations, using two cross-products per sample.

\begin{theorem}\label{thm:var}
Suppose Assumptions (A1)--(A5) hold. Then for every $\epsilon>0$, almost surely,
\[
\Prob\big(|\vnz^{-2}\hvnz^2-1|<\epsilon\ \big|\ \cE\big)\to1 .
\]
\end{theorem}

\begin{remark}
The truncation in $\widetilde Z$ is needed in the proof only to bound fourth-order cumulants when the fourth moments may be infinite. Its level $\eta_nn^{1/(2+\zeta)}\Upsilon_n$ grows with $n$. In the numerical work of Section~\ref{sec:sim} we use the untruncated version ($\widetilde Z=Z$), which corresponds to letting the truncation level be arbitrarily large, and it performs well even for the heavy-tailed models.
\end{remark}

\subsection{The test}

Combining Theorems~\ref{thm:clt} and~\ref{thm:var} with Slutsky's lemma gives $\hvnz^{-1}U_{n,m}\dto\mathcal N(0,1)$ under $H_0$. Since $U_{n,m}$ estimates $\Dl\ge0$, we reject $H_0$ for large values and use the critical region
\[
\mathcal R_{n,m}=\big\{\hvnz^{-1}U_{n,m}>z_\alpha\big\},
\]
where $z_\alpha$ is the upper $\alpha$ quantile of $\mathcal N(0,1)$.

\begin{theorem}\label{thm:test}
Suppose Assumptions (A1)--(A5) hold, and let $\Prob_{H_0}$ and $\Prob_{H_1}$ denote probabilities under $H_0$ and $H_1$. Then:
\begin{enumerate}
\item[(i)] $\Prob_{H_0}(\mathcal R_{n,m})\to\alpha$;
\item[(ii)] if $\Dl\big/\big\{\tr(\Sigma^{X2})/n^2+\tr(\Sigma^{Y2})/m^2\big\}^{1/2}\to\infty$, then $\Prob_{H_1}(\mathcal R_{n,m})\to1$;
\item[(iii)] under local alternatives with $\lambda_{\max}(\Sigma)\Dl/n=o(\vnz^2)$,
\[
\Prob_{H_1}(\mathcal R_{n,m})-\Phi\big(-z_\alpha+\Dl/\vnz\big)\to0\quad\text{almost surely},
\]
where $\Phi$ is the standard normal distribution function.
\end{enumerate}
\end{theorem}

When the eigenvalues of $\Sigma^X$ and $\Sigma^Y$ are bounded, condition (ii) reduces to $n^{1/2}\Dl\to\infty$ under (A4). This is the same detection boundary as for the complete-data test of \citet{ChenQin2010}, so the missing values cost only a constant factor in $\vnz$ and do not change the rate. Part (iii) shows that the asymptotic power is governed by $\Dl/\vnz$. By Proposition~\ref{prop:naive}, the naive statistic targets $\sum_k\pi_k^2\delta_k^2$ instead of $\Dl$, even when the missingness rates of the two samples are equal. If $\pi_k\equiv\pi$ does not depend on $k$, this is only a rescaling and no power is lost (see Section~\ref{sec:sim}). If $\pi_k$ varies with $k$, the coordinates with more missing values are down-weighted in the signal but not in the noise, and signals concentrated on those coordinates are harder to detect.

\section{Examples}\label{sec:examples}

The following models satisfy (A1)--(A3) and have infinite fourth moments, so that methods requiring $\E|W_{ik}|^4<\infty$ do not apply. All three are taken from \citet{BhattacharjeeYadav2026}, where Assumptions (A1)--(A3) are verified for one sample. Since the assumptions are imposed separately on each sample, the verification carries over directly.

Let $\{\xi^{(i)}_k\}$ be independent random variables with density
\begin{equation}\label{eq:density}
f_i(x)=\big(1-(i+1)^{-2}\big)\frac{1}{\sqrt{2\pi}\,s_i}e^{-x^2/(2s_i^2)}+\frac{14\sqrt2}{(i+1)^2}|x|^{-4.5}\I(|x|>2),\qquad x\in\R,
\end{equation}
where $s_i^2=(1-(i+1)^{-2})^{-1}\{3-(28/3)(i+1)^{-2}\}$. Then $\Var(\xi_k^{(i)})=3$ for every $i$, while $\E|\xi^{(i)}_k|^{r}<\infty$ only for $r<3.5$, and the observations are not identically distributed across $i$.

\begin{example}[Independent model]
$\WX_{ik}=\xi^{(i)}_k$ and $\WY_{jk}=s\,\tilde\xi^{(j)}_k$ for an independent copy $\tilde\xi$ and a scale $s>0$. Assumption (A3) holds with $\zeta=2/3$ and $\eta_n=(\log n)^{-1}n^{-1/3}$, and (A1)--(A2) hold trivially.
\end{example}

\begin{example}[Bilinear model]
$\WX_{ik}=\xi^{(i)}_k+0.2\,\xi^{(i)}_{k-1}\WX_{i,k-2}$, and $\WY_{jk}$ is generated by the same recursion from an independent copy, multiplied by $s>0$. Here $\Var(\WX_{ik})=3/0.88\approx3.41$ and $\Cov(\WX_{ik},\WX_{i\ell})=0$ for $k\ne\ell$, while $\E|\WX_{ik}|^3<\infty$ and $\E|\WX_{ik}|^4=\infty$. Assumption (A1) follows from \citet{Pham1986}.
\end{example}

\begin{example}[Random-coefficient autoregressive model]
$\WX_{ik}=0.1\,\nu^{(i)}_k\WX_{i,k-1}+\xi^{(i)}_k$ with independent standard normal $\nu^{(i)}_k$, and $\WY_{jk}$ is defined analogously and scaled by $s$. Assumption (A1) follows from \citet{CarrascoChen2002}, and (A2)--(A3) hold with $\zeta=2/3$.
\end{example}

In each example, Theorems~\ref{thm:clt}, \ref{thm:var} and~\ref{thm:test}(i) hold under (A4)--(A5) with $\Upsilon_n^2=1$, and Theorem~\ref{thm:test}(ii) holds if, in addition, $n^{1/2}\Dl\to\infty$.

\section{Simulation study}\label{sec:sim}

\subsection{Design}

We compare three tests at nominal level $\alpha=0.05$:
\begin{description}
\item[(A)] the proposed test $\mathcal R_{n,m}$, based on $U_{n,m}$ and $\hvnz$ from \eqref{eq:vhat} without truncation;
\item[(B)] NN, the naive-normalisation test that standardises $T^N_{n,m}$ by the analogue of \eqref{eq:vhat} with $g^X_k,g^Y_k,h_k$ replaced by $\{n(n-1)\}^{-1},\{m(m-1)\}^{-1},(nm)^{-1}$. This is the natural two-sample extension of the normalisation of \citet{Yin2021};
\item[(C)] CQ-MI, the test of \citet{ChenQin2010} applied after replacing each missing entry by its available-case coordinate mean, with the variance estimated as in (A) on the imputed data.
\end{description}
Complete-case analysis is not feasible in our designs, because almost no observation is fully observed.

\paragraph{Noise models} We use three noise models: (M1) a Gaussian AR(1) process across coordinates with $\rho=0.5$ and unit variance; (M2) the bilinear model of Example~2; and (M3) the random-coefficient AR model of Example~3. For the second sample we take $\WY_j=1.2\,\widetilde W_j$, where $\widetilde W_j$ is generated as $\WX_i$, so that $\Sigma^Y=1.44\,\Sigma^X\neq\Sigma^X$. Models M2 and M3 have infinite fourth moments and non-identically distributed observations.

\paragraph{Missing patterns} We consider three missing patterns.
\begin{description}
\item[P1] (sparse $X$, dense $Y$) For odd $i$, $\eX_{ik}=0$ only for $k=((i-1)/2\bmod p)+1$. For even $i$, $\eX_{ik}\sim\mathrm{Bernoulli}\{1-(n\log^2n)^{-1}-0.2/(n(k+1))\}$, as in \citet{BhattacharjeeYadav2026}. For the second sample, $\eY_{jk}\sim\mathrm{Bernoulli}(q^Y_k)$ with $q^Y_k=0.6+0.3(k-1)/(p-1)$. No $X$-observation is complete, and $q^X_k\to1$.
\item[P2] (dense, equal) $q^X_k=q^Y_k=0.8$.
\item[P3] (dense, unequal) $q^X_k=0.9$ and $q^Y_k=0.6$.
\end{description}

\paragraph{Means and dimensions} Let $v=(v_1,\dots,v_p)^{\top}$ have i.i.d.\ $\mathrm{Unif}(0,1)$ entries, drawn once and held fixed. We set $\mu^Y=v$, so the common mean under $H_0$ is \emph{not} zero, and $\mu^X=v+\gamma v$ with $\gamma=a\,\sigma_M\,n^{-1/2}p^{-1/4}$, where $\sigma_M$ is the marginal standard deviation of the model and $a\in\{0,2,4,6,8\}$. The value $a=0$ gives $H_0$, and this scaling keeps $\Dl/\vnz$ comparable across $(n,p)$. We use $(n,m)\in\{(100,150),(200,300)\}$ and $p\in\{n/2,n,2n\}$, i.e.\ $\theta\in\{0.5,1,2\}$ and $\kappa=2/3$. Size is based on $1000$ replications and power on $500$ replications.

\subsection{Results}

\paragraph{Size} Table~\ref{tab:size} reports the empirical sizes. With 1000 replications, the Monte Carlo standard error of an empirical size near $0.05$ is about $0.007$. Across all $54$ configurations, the empirical size of the proposed test lies between $0.040$ and $0.073$, with averages of $0.056$, $0.059$ and $0.058$ under P1, P2 and P3. This holds for the heavy-tailed models M2 and M3, for which fourth moments do not exist, and for the sparse pattern P1, in which no $X$-observation is complete. The mild excess over $0.05$ is most visible for $n=100$ and decreases with $n$. It is typical of normal approximations to $U$-statistics of this type. The naive-normalisation test is well calibrated only under P2, where the two samples have equal missingness rates. Under P1 and P3 its size averages $0.90$ and $0.97$ and reaches $1$ for $n=200$, as predicted by Proposition~\ref{prop:naive}. Mean imputation is even more harmful: CQ-MI is oversized under all three patterns, including P2. A direct calculation shows that replacing missing values by the available-case mean adds a positive bias $\sum_k\sigma^X_{kk}\{1/c^X_k-(c^X_k-1)/(n(n-1))\}\approx\sum_k\sigma^X_{kk}(1-(\pi^X_k)^2)/c^X_k$ to the first term of the $U$-statistic, and similarly for the second term. This bias is of order $p/n$, which is much larger than the standard deviation $p^{1/2}/n$, and the imputation also shrinks the estimated variance.

\begin{figure}[t]
\centering
\includegraphics[width=\textwidth]{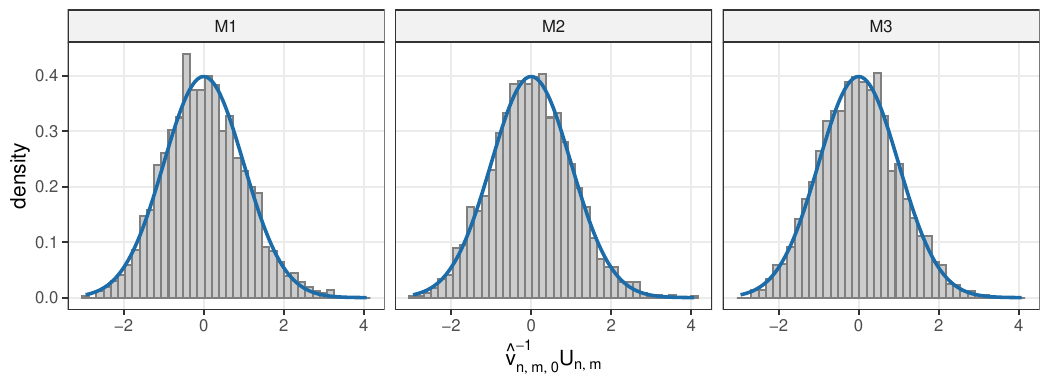}\\[2mm]
\includegraphics[width=\textwidth]{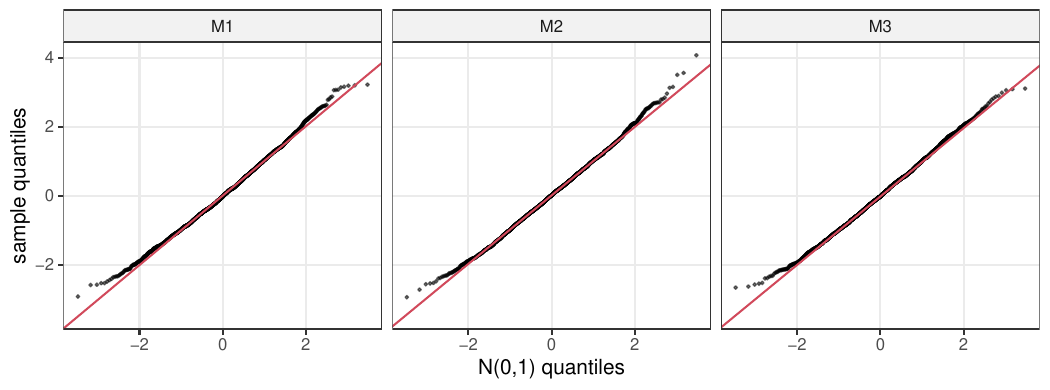}
\caption{Null distribution of the standardised statistic $\hvnz^{-1}U_{n,m}$ under pattern P1 with $(n,m,p)=(200,300,200)$ (2000 replications). Top: histograms with the $\mathcal N(0,1)$ density. Bottom: normal Q--Q plots.}
\label{fig:null}
\end{figure}

\begin{figure}[t]
\centering
\includegraphics[width=\textwidth]{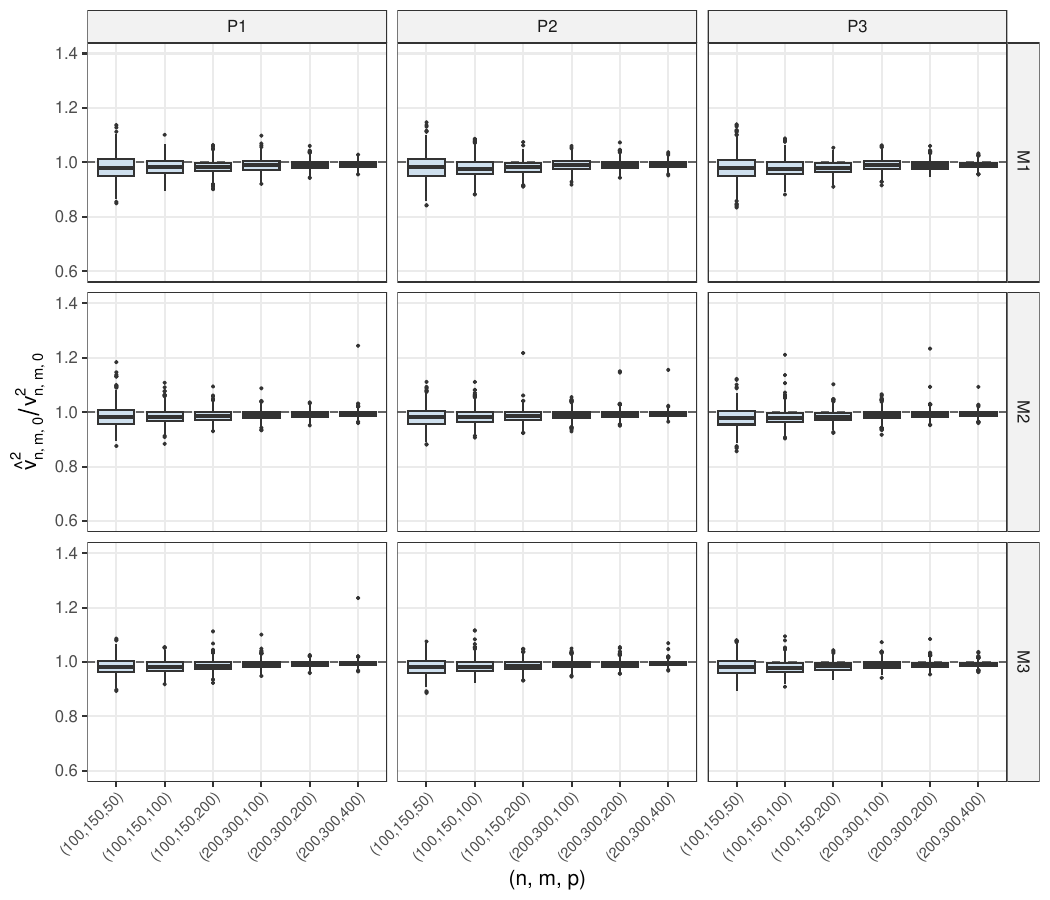}
\caption{Ratio $\hvnz^2/\vnz^2$ of the estimated to the exact conditional null variance (computed from the true $\Sigma^X,\Sigma^Y$ and the realised $\cE$), across dimensions, models and missing patterns.}
\label{fig:vratio}
\end{figure}

\paragraph{Null distribution and variance estimation} Figure~\ref{fig:null} shows that the null distribution of $\hvnz^{-1}U_{n,m}$ is very close to $\mathcal N(0,1)$ under the sparse pattern P1. For M1, M2 and M3 the sample means are $0.011$, $0.014$ and $0.003$, the standard deviations are $0.999$, $1.001$ and $0.989$, and the Kolmogorov--Smirnov $p$-values are $0.46$, $1.00$ and $0.86$. Figure~\ref{fig:vratio} compares $\hvnz^2$ with the exact conditional variance $\vnz^2$, computed from the true covariance matrices and the realised missing pattern. The median ratio is about $0.99$ in every configuration, and the spread shrinks as $(n,p)$ grows, in agreement with Theorem~\ref{thm:var}.

\begin{figure}[t]
\centering
\includegraphics[width=\textwidth]{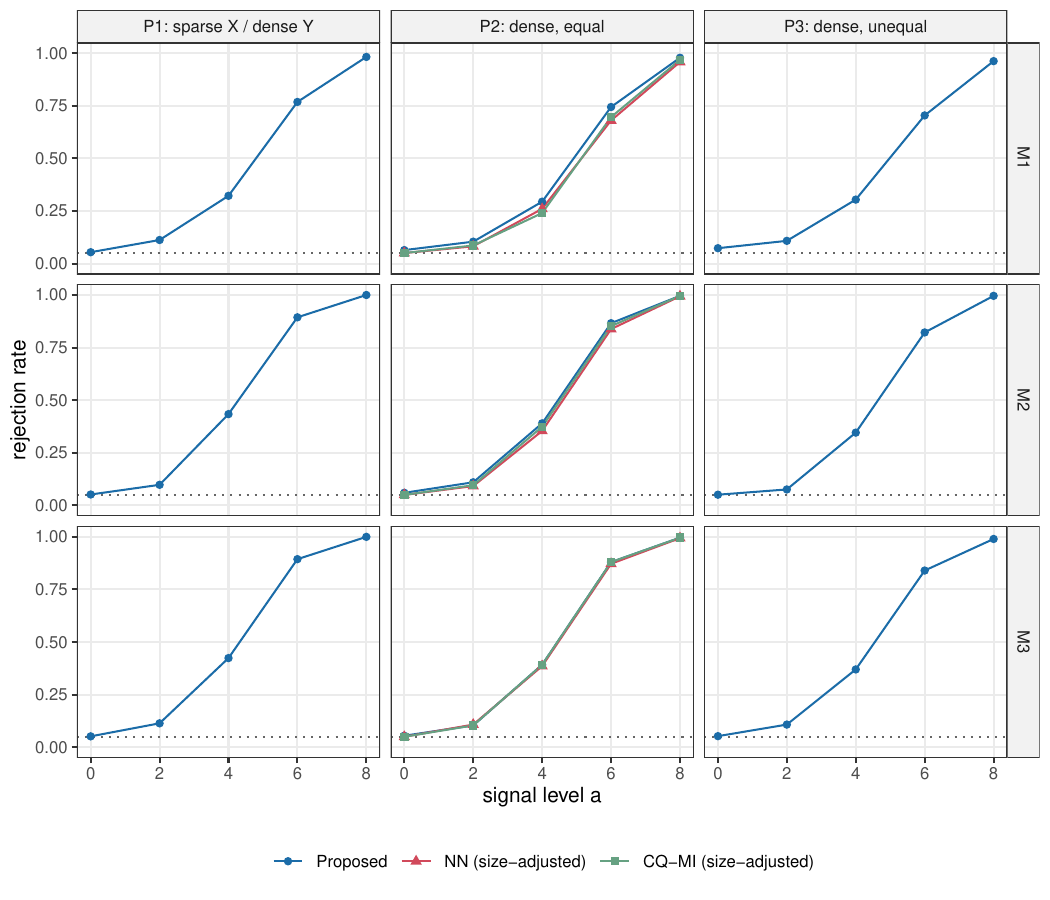}
\caption{Empirical power at level $0.05$ against the signal level $a$ for $(n,m,p)=(200,300,200)$. The proposed test uses the nominal critical value. NN and CQ-MI are shown with size-adjusted critical values, because with nominal critical values they are oversized under P1 and P3 (Table~\ref{tab:size}).}
\label{fig:power}
\end{figure}

\begin{figure}[t]
\centering
\includegraphics[width=\textwidth]{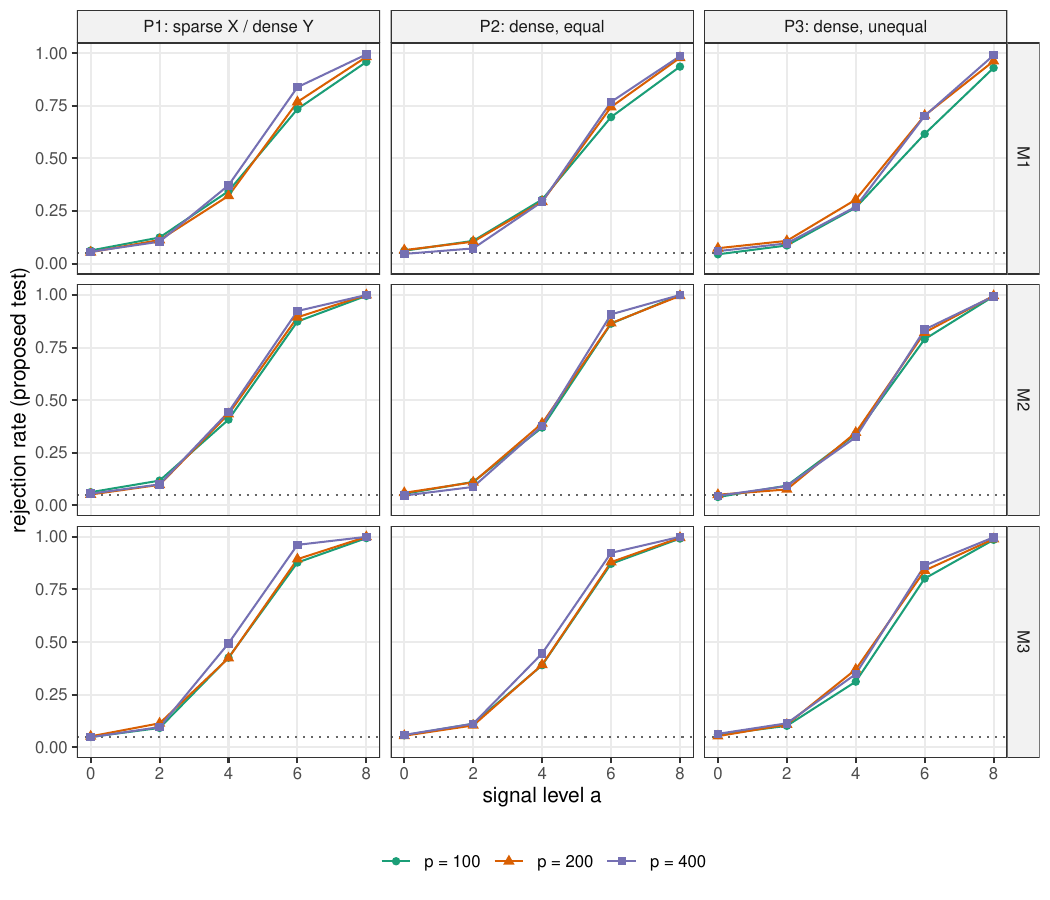}
\caption{Power of the proposed test for $n=200$, $m=300$ and $p\in\{100,200,400\}$. With the signal scaled as $\gamma\propto n^{-1/2}p^{-1/4}$, the curves nearly coincide, in line with Theorem~\ref{thm:test}(iii).}
\label{fig:powerdim}
\end{figure}

\paragraph{Power} Table~\ref{tab:power} and Figures~\ref{fig:power}--\ref{fig:powerdim} report the empirical power. The power of the proposed test increases with the signal level $a$ and reaches $0.96$--$1$ at $a=8$ for every model and pattern. Because the signal was scaled as $\gamma\propto n^{-1/2}p^{-1/4}$, the power curves for $p=100,200,400$ nearly coincide (Figure~\ref{fig:powerdim}). This is consistent with Theorem~\ref{thm:test}(iii), since $\Dl/\vnz$ is then approximately constant in $p$. Under P2, the only pattern in which the competitors are approximately calibrated, the proposed test and the size-adjusted versions of NN and CQ-MI have nearly identical power. This is expected, because with a common, coordinate-independent missingness rate $T^N_{n,m}$ is essentially a rescaled version of $U_{n,m}$. Under P1 and P3, by contrast, the null distributions of NN and CQ-MI depend on the unknown common mean. Calibrating them would require knowledge of $\mu$, so they cannot be turned into valid tests, whereas the proposed test needs no such calibration.

\begin{table}[t]\centering\small
\caption{Empirical size (nominal level $0.05$, 1000 replications) of the proposed test (A), the naive-normalisation test NN (B) and Chen--Qin after mean imputation CQ-MI (C).}
\label{tab:size}
\setlength{\tabcolsep}{4pt}
\begin{tabular}{lrrr ccc ccc ccc}
\toprule
& & & & \multicolumn{3}{c}{P1 (sparse/dense)} & \multicolumn{3}{c}{P2 (dense, equal)} & \multicolumn{3}{c}{P3 (dense, unequal)}\\
\cmidrule(lr){5-7}\cmidrule(lr){8-10}\cmidrule(lr){11-13}
Model & $n$ & $m$ & $p$ & A & B & C & A & B & C & A & B & C\\
\midrule
M1 & 100 & 150 & 50 & 0.063 & 0.906 & 0.415 & 0.068 & 0.068 & 0.635 & 0.064 & 0.997 & 0.862\\
 & 100 & 150 & 100 & 0.057 & 0.997 & 0.570 & 0.065 & 0.074 & 0.883 & 0.069 & 1.000 & 0.984\\
 & 100 & 150 & 200 & 0.048 & 1.000 & 0.802 & 0.065 & 0.074 & 0.976 & 0.066 & 1.000 & 0.999\\
 & 200 & 300 & 100 & 0.062 & 1.000 & 0.577 & 0.061 & 0.062 & 0.869 & 0.044 & 1.000 & 0.983\\
 & 200 & 300 & 200 & 0.054 & 1.000 & 0.791 & 0.064 & 0.073 & 0.981 & 0.073 & 1.000 & 1.000\\
 & 200 & 300 & 400 & 0.056 & 1.000 & 0.971 & 0.046 & 0.054 & 1.000 & 0.059 & 1.000 & 1.000\\
\midrule
M2 & 100 & 150 & 50 & 0.064 & 0.414 & 0.493 & 0.057 & 0.062 & 0.759 & 0.069 & 0.746 & 0.924\\
 & 100 & 150 & 100 & 0.048 & 0.683 & 0.704 & 0.065 & 0.063 & 0.949 & 0.060 & 0.940 & 0.994\\
 & 100 & 150 & 200 & 0.063 & 0.919 & 0.908 & 0.059 & 0.057 & 0.996 & 0.049 & 0.995 & 0.999\\
 & 200 & 300 & 100 & 0.063 & 0.984 & 0.722 & 0.055 & 0.052 & 0.948 & 0.040 & 1.000 & 0.999\\
 & 200 & 300 & 200 & 0.052 & 1.000 & 0.905 & 0.060 & 0.066 & 0.994 & 0.051 & 1.000 & 1.000\\
 & 200 & 300 & 400 & 0.056 & 1.000 & 0.990 & 0.047 & 0.049 & 1.000 & 0.046 & 1.000 & 1.000\\
\midrule
M3 & 100 & 150 & 50 & 0.071 & 0.500 & 0.502 & 0.058 & 0.058 & 0.755 & 0.054 & 0.808 & 0.944\\
 & 100 & 150 & 100 & 0.052 & 0.771 & 0.720 & 0.060 & 0.059 & 0.941 & 0.058 & 0.960 & 0.995\\
 & 100 & 150 & 200 & 0.057 & 0.955 & 0.917 & 0.054 & 0.065 & 0.995 & 0.058 & 1.000 & 1.000\\
 & 200 & 300 & 100 & 0.049 & 0.996 & 0.706 & 0.057 & 0.059 & 0.945 & 0.060 & 1.000 & 0.997\\
 & 200 & 300 & 200 & 0.052 & 1.000 & 0.908 & 0.055 & 0.052 & 1.000 & 0.053 & 1.000 & 1.000\\
 & 200 & 300 & 400 & 0.048 & 1.000 & 0.990 & 0.059 & 0.058 & 1.000 & 0.064 & 1.000 & 1.000\\
\bottomrule
\end{tabular}
\end{table}

\begin{table}[t]\centering\small
\caption{Empirical power at level $0.05$ for $n=200$, $m=300$ (500 replications; rows $a=0$: 1000 replications). Columns A: proposed test with nominal critical value, for $p\in\{100,200,400\}$ under each pattern. Under P2, where all three tests are approximately calibrated, NN (B) and CQ-MI (C) are also shown for $p=200$ with size-adjusted critical values. Under P1 and P3 the null distributions of B and C depend on the unknown common mean (Proposition~\ref{prop:naive}), so size-adjusted power is not meaningful and is omitted.}
\label{tab:power}
\setlength{\tabcolsep}{3.5pt}
\begin{tabular}{lr ccc ccc ccc cc}
\toprule
& & \multicolumn{3}{c}{P1: A} & \multicolumn{3}{c}{P2: A} & \multicolumn{3}{c}{P3: A} & \multicolumn{2}{c}{P2, $p=200$}\\
\cmidrule(lr){3-5}\cmidrule(lr){6-8}\cmidrule(lr){9-11}\cmidrule(lr){12-13}
Model & $a$ & $p{=}100$ & $200$ & $400$ & $100$ & $200$ & $400$ & $100$ & $200$ & $400$ & B & C\\
\midrule
M1 & 0 & 0.062 & 0.054 & 0.056 & 0.061 & 0.064 & 0.046 & 0.044 & 0.073 & 0.059 & 0.050 & 0.050\\
 & 2 & 0.124 & 0.112 & 0.104 & 0.108 & 0.104 & 0.072 & 0.086 & 0.108 & 0.096 & 0.082 & 0.086\\
 & 4 & 0.344 & 0.322 & 0.372 & 0.304 & 0.294 & 0.294 & 0.266 & 0.304 & 0.270 & 0.260 & 0.240\\
 & 6 & 0.734 & 0.768 & 0.838 & 0.696 & 0.744 & 0.768 & 0.616 & 0.704 & 0.702 & 0.680 & 0.696\\
 & 8 & 0.958 & 0.982 & 0.994 & 0.936 & 0.978 & 0.986 & 0.930 & 0.962 & 0.990 & 0.958 & 0.968\\
\midrule
M2 & 0 & 0.063 & 0.052 & 0.056 & 0.055 & 0.060 & 0.047 & 0.040 & 0.051 & 0.046 & 0.050 & 0.050\\
 & 2 & 0.118 & 0.098 & 0.100 & 0.112 & 0.110 & 0.088 & 0.094 & 0.076 & 0.092 & 0.092 & 0.096\\
 & 4 & 0.408 & 0.434 & 0.444 & 0.370 & 0.390 & 0.378 & 0.338 & 0.346 & 0.324 & 0.354 & 0.374\\
 & 6 & 0.874 & 0.894 & 0.924 & 0.864 & 0.866 & 0.908 & 0.790 & 0.822 & 0.836 & 0.838 & 0.852\\
 & 8 & 0.996 & 1.000 & 1.000 & 1.000 & 0.996 & 1.000 & 0.994 & 0.996 & 0.994 & 0.994 & 0.996\\
\midrule
M3 & 0 & 0.049 & 0.052 & 0.048 & 0.057 & 0.055 & 0.059 & 0.060 & 0.053 & 0.064 & 0.050 & 0.050\\
 & 2 & 0.092 & 0.114 & 0.096 & 0.112 & 0.104 & 0.112 & 0.102 & 0.108 & 0.114 & 0.108 & 0.104\\
 & 4 & 0.426 & 0.424 & 0.494 & 0.390 & 0.392 & 0.446 & 0.312 & 0.370 & 0.348 & 0.386 & 0.392\\
 & 6 & 0.878 & 0.894 & 0.962 & 0.872 & 0.880 & 0.924 & 0.802 & 0.840 & 0.864 & 0.872 & 0.880\\
 & 8 & 0.994 & 1.000 & 1.000 & 0.992 & 0.996 & 1.000 & 0.986 & 0.990 & 0.998 & 0.994 & 0.996\\
\bottomrule
\end{tabular}
\end{table}

\section{Application to EEG data of alcoholic and control subjects}\label{sec:real}

\subsection{The data}\label{sec:real-data}

We illustrate the method on the EEG data of the UCI Machine Learning Repository (EEG Database, \url{https://archive.ics.uci.edu/dataset/121/eeg+database}), which were analysed without missing values by \citet{XueYao2020}. The data come from a study of the genetic predisposition to alcoholism. Each of $122$ subjects, $77$ alcoholic (files \texttt{co2a*}, \texttt{co3a*}) and $45$ controls (files \texttt{co2c*}, \texttt{co3c*}), was exposed to a sequence of up to $120$ visual stimuli (one picture, or two pictures that match or do not match). For every trial the voltage was recorded at $64$ scalp electrodes, sampled at $256$\,Hz for one second. The question of interest is whether the mean EEG response of alcoholic subjects differs from that of controls.

The recordings are incomplete for two reasons. First, many trial positions are absent from a subject's record: across the $122\times120$ possible subject--trial pairs only $11{,}074$ files exist. Second, $95$ trials carry an error flag in their header, $17$ files contain no signal, and in one recorded trial four of the eight electrode groups are flat zero lines. Any analysis based on a fixed set of trials therefore has to deal with missing values. Discarding incomplete subjects is not a viable option, as shown below.

\subsection{Construction of the feature vectors}\label{sec:real-prep}

We reduce each subject to a vector of dimension $p=128$ as follows.
\begin{enumerate}
\item For each trial and electrode, the $256$ voltages are averaged, giving $64$ values per trial.
\item The $64$ electrodes are grouped into $8$ clusters of $8$ consecutive electrodes (channels $0$--$7$, $8$--$15$, \dots, $56$--$63$ in the recording order), and the values in each cluster are averaged. This gives $8$ values per trial.
\item We use $16$ trial positions, namely those with the largest number of valid recordings over all $122$ subjects (trials $15$, $43$, $47$, $51$, $55$, $67$, $71$, $78$, $79$, $83$, $87$, $91$, $99$, $106$, $107$ and $115$, each validly recorded for $100$--$106$ subjects). Concatenating the $8$ cluster means of these $16$ trials gives $p=16\times8=128$ features. Feature $k=8(t-1)+c$ is the mean of electrode cluster $c$ in the $t$th selected trial.
\item A trial position that is absent, carries an error flag or contains no signal is treated as missing. All $8$ features of that trial are then missing, so the missing entries occur in blocks of $8$ consecutive coordinates. The same applies to the flat-zero clusters mentioned above.
\end{enumerate}
The first sample $X_1,\dots,X_n$ consists of the $n=45$ controls and the second sample $Y_1,\dots,Y_m$ of the $m=77$ alcoholic subjects, so $p/n\approx2.8$, $p/m\approx1.7$ and $n/m\approx0.58$. Averaging over time and over electrode clusters reduces noise, and selecting the most frequently recorded trials keeps the missing proportion moderate, while the dimension remains larger than both sample sizes. The cleaned data sets (in the format $p$ rows $\times$ subjects, with $0$ coding a missing value) and the R script that produces them are part of the supplementary material and are available at \url{https://github.com/shivkky/Final-EEG-data-for-dense-MCAR-pattern}.

\subsection{The missing pattern and the assumptions}\label{sec:real-miss}

\begin{table}[!htbp]
\centering
\caption{EEG data: description of the missing pattern. A trial is missing when it is absent, flagged as an error or empty; all $8$ features of a missing trial are missing.}
\label{tab:realmiss}
\begin{tabular}{lcc}
\toprule
& Control & Alcoholic\\
\midrule
Number of subjects & 45 & 77\\
Missing entries (\%) & 15.6 & 17.0\\
Completely observed subjects & 7 & 16\\
Missing trials per subject: median (max) & 2 (10) & 2 (12)\\
Observed proportion of a trial: range & 0.76--0.91 & 0.78--0.87\\
$\min_k c_k$ (observed values of a feature) & 34 & 60\\
$\min_{k,\ell} c_{k\ell}/n$ (jointly observed pairs; $n$ = group size) & 0.58 & 0.64\\
\bottomrule
\end{tabular}
\end{table}

\begin{figure}[!htbp]
\centering
\includegraphics[width=\textwidth]{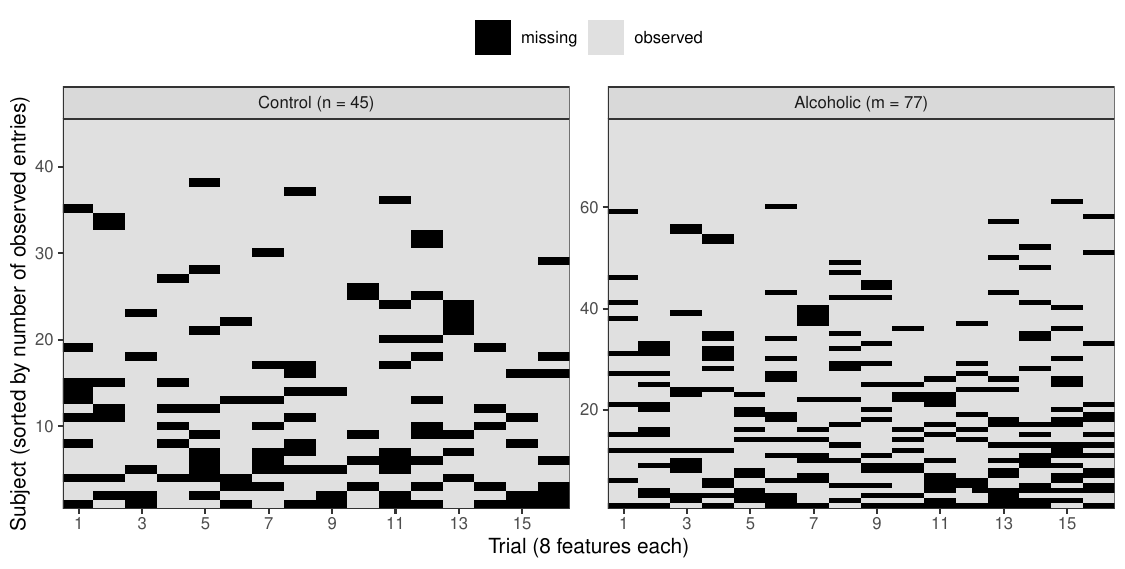}
\caption{EEG data: missing pattern of the $128$ features (black: missing). Each row is a subject, sorted by the number of observed entries; each trial occupies $8$ consecutive columns.}
\label{fig:realmiss}
\end{figure}

Table~\ref{tab:realmiss} and Figure~\ref{fig:realmiss} describe the missing pattern. The proportion of missing entries is $15.6\%$ among controls and $17.0\%$ among alcoholic subjects. Most subjects miss two of the $16$ trials, a few miss as many as $10$ or $12$, and each trial is observed for $76$--$91\%$ of the subjects of a group. Only $7$ controls and $16$ alcoholic subjects are completely observed, so a complete-case analysis would discard four fifths of the subjects and would leave only $7$ controls for $128$ features.

\begin{figure}[!htbp]
\centering
\includegraphics[width=\textwidth]{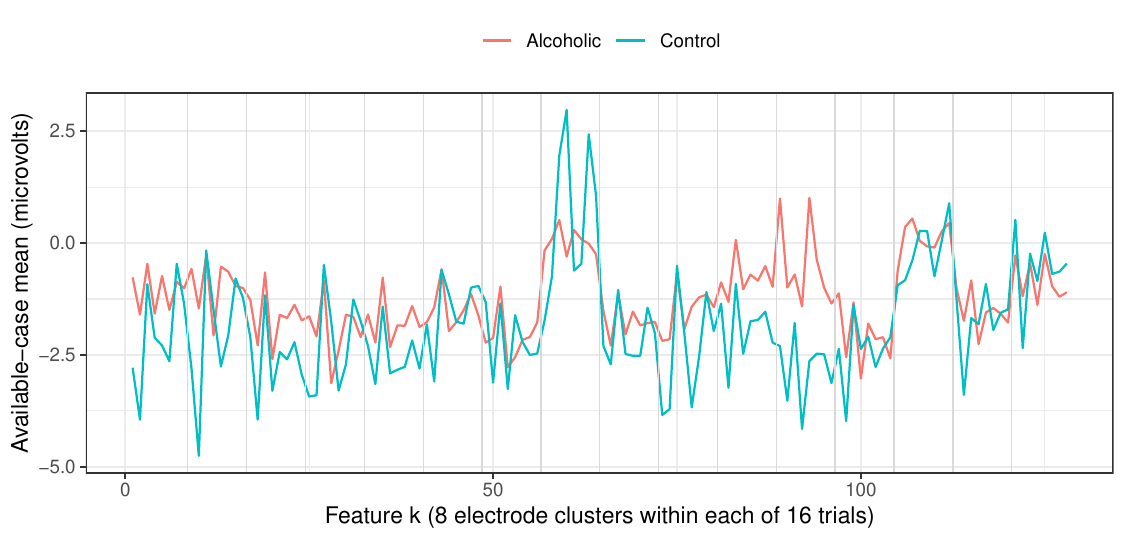}
\caption{EEG data: available-case means of the $128$ features for the $45$ control and $77$ alcoholic subjects. Vertical lines separate the $16$ trials; within a trial the $8$ features are the electrode-cluster means.}
\label{fig:realmeans}
\end{figure}

We now discuss the assumptions of Section~\ref{sec:model}.
\begin{itemize}
\item \emph{Missingness mechanism.} Missing trials arise from recording failures and from the experimental schedule, neither of which depends on the voltage values. We therefore treat the missingness as completely at random and independent of the measurements. Because a whole trial is lost at once, the indicators $\eX_{ik}$ are strongly dependent across $k$ within a subject (Figure~\ref{fig:realmiss}). This is permitted, since our results condition on $\cE$ and place no restriction on the dependence of the indicators within an observation.
\item \emph{Pair counts, Assumption~(A5).} Every feature is observed for at least $34$ controls and $60$ alcoholic subjects, and every pair of features is jointly observed for at least $58\%$ and $64\%$ of the subjects of the respective group. The counts $c^X_k$, $c^X_{k\ell}$, $c^Y_k$ and $c^Y_{k\ell}$ that enter $U_{n,m}$ and $\hvnz^2$ are therefore of exact order $n$ and $m$, as required.
\item \emph{Dependence and heterogeneity, Assumptions~(A1)--(A2).} The features are correlated across $k$, because neighbouring electrode clusters within a trial and successive trials of the same subject are correlated. Their means and variances differ between trials and clusters (Figure~\ref{fig:realmeans}), and the two groups need not share a covariance matrix. These features are covered by the $\alpha$-mixing, non-identically distributed and unequal-covariance setting of our theory. The mean absolute correlation is $0.37$ between features of the same trial and drops to about $0.11$--$0.13$ for features in different trials, where it stays roughly constant because of a subject-level effect. The correlations therefore decay, but not to zero, so the mixing condition holds only approximately. The permutation check below shows that this does not harm the calibration of the test.
\item \emph{Dimension, Assumption~(A4).} The ratios $p/n\approx2.8$ and $p/m\approx1.7$ are in the proportional regime covered by the theory.
\end{itemize}

Figure~\ref{fig:realmeans} shows the available-case means $\bar X_k=\sum_i\eX_{ik}X_{ik}/c^X_k$ and $\bar Y_k$ of the two groups. The two mean curves have the same shape. Over most trials the controls have slightly lower values, but the differences are small compared with the variability between subjects. The standardised differences $|\bar X_k-\bar Y_k|/s_k$, where $s_k$ is the pooled available-case standard deviation of feature $k$ (median $4.7\,\mu$V), have mean $0.19$ and maximum $0.62$.

\subsection{Test results}\label{sec:real-results}

We test $H_0:\mu^X=\mu^Y$ against $H_1:\mu^X\ne\mu^Y$ with the three procedures of Section~\ref{sec:sim}, using the one-sided rejection region of Section~\ref{sec:theory}. In addition to the $p$-values on the observed data, we report three checks.
\begin{enumerate}
\item[(a)] \emph{Permutation $p$-values.} The group labels are permuted $2000$ times, keeping each subject's vector together with its missing pattern, and each statistic is recomputed. Under $H_0$ and exchangeability of the subjects this gives a $p$-value that does not rely on the normal approximation.
\item[(b)] \emph{Size under relabelling.} For $500$ random relabellings, under which $H_0$ holds by construction, we record how often each test rejects at the $5\%$ level with its normal critical value. This is a size check that uses the real covariance structure and the real missing pattern.
\item[(c)] \emph{Stability.} For $500$ subsamples containing $90\%$ of each group, drawn without replacement, we record how often each test rejects. We do not use the bootstrap with replacement here, because duplicated subjects enter the cross products $X_{ik}X_{i'k}$ of the $U$-statistic as if they were independent and inflate the rejection rates of all tests.
\end{enumerate}

\begin{table}[!htbp]
\centering
\caption{EEG alcoholism data ($n=45$ control, $m=77$ alcoholic subjects, $p=128$). Row 1: one-sided $p$-values on the observed data from the normal approximation. Row 2: rejection percentages at level $0.05$ over 500 subsamples containing 90\% of each group, drawn without replacement. Row 3: permutation $p$-values from 2000 random relabellings. Row 4: rejection percentages, using the normal approximation, over 500 random relabellings, under which $H_0$ holds.}
\label{tab:realdata}
\begin{tabular}{lccc}
\toprule
& Proposed (A) & NN (B) & CQ-MI (C)\\
\midrule
$p$-value (observed data) & 0.155 & 0.239 & 0.001\\
Rejection \% (90\% subsamples) & 12.0 & 5.6 & 94.6\\
Permutation $p$-value & 0.142 & 0.219 & 0.150\\
Rejection \% (permutation) & 8.4 & 8.0 & 50.6\\
\bottomrule
\end{tabular}
\end{table}

\begin{figure}[!htbp]
\centering
\includegraphics[width=0.8\textwidth]{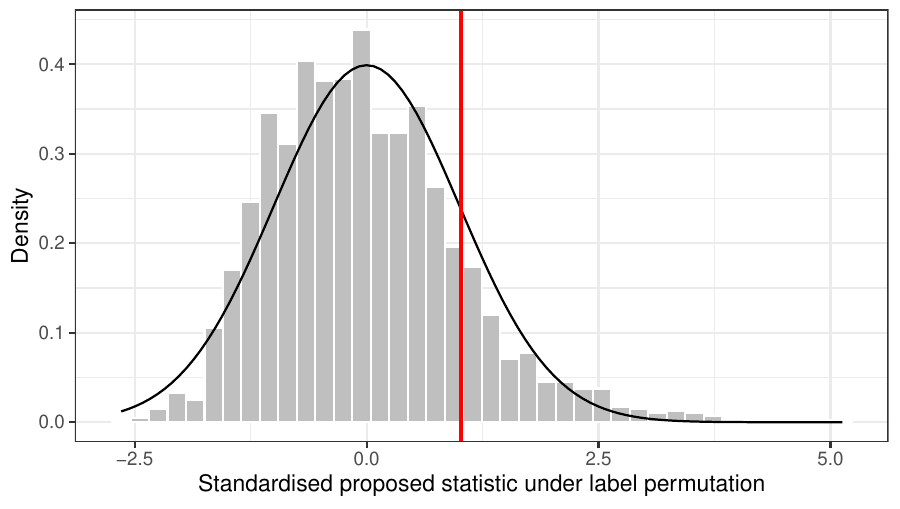}
\caption{EEG data: distribution of the standardised proposed statistic $\hvnz^{-1}U_{n,m}$ over $2000$ random permutations of the group labels, with the $\mathcal N(0,1)$ density. The vertical line marks the observed value $1.01$.}
\label{fig:realperm}
\end{figure}

Table~\ref{tab:realdata} reports the results.

\paragraph{Proposed test} The proposed statistic is $U_{n,m}=36.46$ with estimated null standard deviation $\hvnz=35.95$, so that $\hvnz^{-1}U_{n,m}=1.01$ and the one-sided $p$-value is $0.155$. The permutation $p$-value, $0.142$, agrees closely with it. Figure~\ref{fig:realperm} shows that the permutation distribution of the standardised statistic has mean $-0.02$ and standard deviation $1.03$, close to $\mathcal N(0,1)$, with a slightly heavier right tail. Under random relabelling the test rejects in $8.4\%$ of cases. This mild excess over $5\%$ for samples of size $45$ and $77$ is of the same nature as the excess observed in the simulations for $n=100$, and it decreases with the sample sizes. These facts confirm, on real data with block-structured missingness, that the conditional normal approximation of Theorem~\ref{thm:clt} and the variance estimator of Theorem~\ref{thm:var} are reliable. At level $0.05$ the proposed test does not reject $H_0$, and it rejects in only $12\%$ of the $90\%$-subsamples.

\paragraph{Naive normalisation} The NN test leads to the same conclusion ($p=0.239$; permutation $p=0.219$) and is about as well calibrated as the proposed test under relabelling ($8.0\%$). This agrees with Proposition~\ref{prop:naive}: the bias of NN is proportional to $\sum_k\mu_k^2(\pi^X_k-\pi^Y_k)^2$, which is small here because the missing proportions of the two groups are nearly equal ($15.6\%$ and $17.0\%$). With more unequal missingness rates, as in patterns P1 and P3 of the simulation study, this would no longer be the case.

\paragraph{Mean imputation} The CQ-MI test gives the normal-approximation $p$-value $0.001$ and rejects in $94.6\%$ of the subsamples. This apparent evidence is an artefact of mean imputation. Under random relabelling, when $H_0$ holds exactly, CQ-MI rejects in $50.6\%$ of cases, and its permutation $p$-value, $0.150$, is essentially the same as that of the proposed test. As explained in Section~\ref{sec:sim}, imputing the available-case mean adds a positive bias of order $p/n$ to the statistic and shrinks its estimated variance. With $p/n\approx2.8$ and about $16\%$ of the entries imputed, the bias dominates the standard deviation, which is of order $p^{1/2}/n$. The $95\%$ quantile of the CQ-MI statistic under relabelling is $4.77$ instead of $1.645$. An analyst who imputes and applies the Chen--Qin test would therefore wrongly conclude that the two groups differ.

\subsection{Power under the real dependence and missing pattern}\label{sec:real-power}

To assess how much signal the proposed test can detect in these data, we carry out a semi-synthetic experiment that keeps the real covariance structure, heterogeneity and missing pattern. In each of $500$ replications the $122$ subjects are randomly split into groups of $45$ and $77$, so that $H_0$ holds, and the shift
\[
\delta_k=a\,s_k\,n^{-1/2}p^{-1/4},\qquad k=1,\dots,p,
\]
is added to the \emph{observed} entries of the second group, with the scaling of the simulation study and $a\in\{0,1,2,3,4,5,6,8\}$. Missing entries remain missing. At $a=4$ the shift is $0.18$ standard deviations in every feature.

\begin{table}[!htbp]
\centering
\caption{EEG data, semi-synthetic study: rejection percentages at level $0.05$ over 500 random relabellings of the $122$ subjects into groups of $45$ and $77$, after adding $\delta_k=a\,s_k\,n^{-1/2}p^{-1/4}$ to the observed entries of the second group. Left: nominal critical value $z_{0.05}$. Right: NN and CQ-MI with critical values adjusted to have size $5\%$ at $a=0$, which is possible only in this artificial set-up.}
\label{tab:realpower}
\begin{tabular}{rccccccc}
\toprule
& \multicolumn{3}{c}{Nominal critical value} & & \multicolumn{2}{c}{Size-adjusted}\\
\cmidrule{2-4}\cmidrule{6-7}
$a$ & Proposed & NN & CQ-MI & & NN & CQ-MI\\
\midrule
0 & 8.4 & 8.0 & 50.6 & & 5.0 & 5.0\\
1 & 12.2 & 12.0 & 51.8 & & 6.8 & 6.6\\
2 & 23.4 & 21.0 & 65.4 & & 15.8 & 16.8\\
3 & 42.6 & 40.8 & 82.8 & & 32.8 & 35.2\\
4 & 67.2 & 66.6 & 94.2 & & 56.8 & 58.0\\
5 & 86.0 & 86.6 & 99.0 & & 80.2 & 81.2\\
6 & 97.8 & 97.4 & 99.8 & & 95.2 & 95.2\\
8 & 100.0 & 100.0 & 100.0 & & 99.8 & 99.8\\
\bottomrule
\end{tabular}
\end{table}

\begin{figure}[!htbp]
\centering
\includegraphics[width=0.75\textwidth]{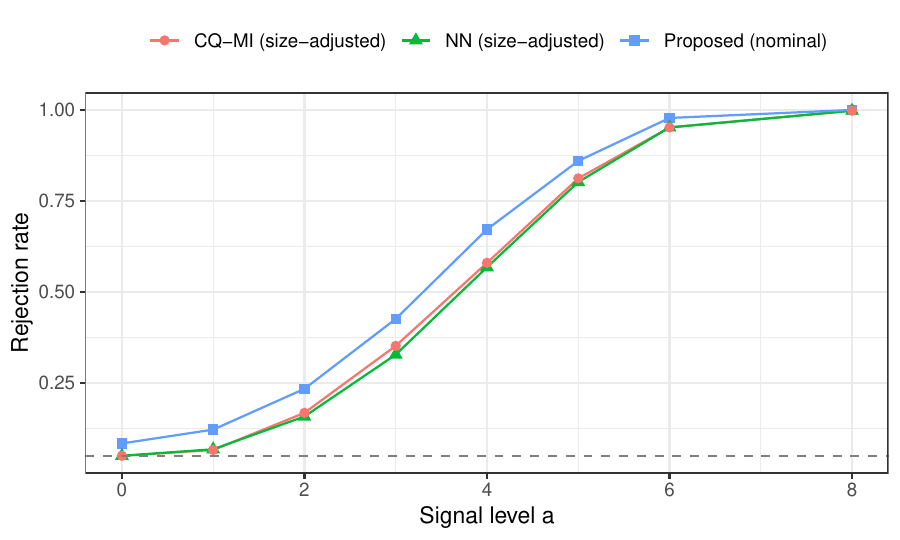}
\caption{EEG data, semi-synthetic study: rejection rates against the signal level $a$. The proposed test uses the nominal critical value $z_{0.05}$; NN and CQ-MI use size-adjusted critical values. The dashed line marks $0.05$.}
\label{fig:realpower}
\end{figure}

Table~\ref{tab:realpower} and Figure~\ref{fig:realpower} show the results. The power of the proposed test with the nominal critical value rises from $0.08$ at $a=0$ to $0.43$ at $a=3$, $0.86$ at $a=5$ and $1$ at $a=8$. The NN test behaves almost identically, as expected when the missingness rates are nearly equal. With the nominal critical value, CQ-MI appears more powerful, but only because it rejects in half of the null replications. Once its critical value is adjusted to give size $5\%$, which requires knowing the null distribution and is possible only in this artificial set-up, its power coincides with that of the other two tests. The proposed test therefore loses nothing in power by handling the missing values through pair counts rather than imputation, and it needs no adjustment to be valid.

The experiment also helps to interpret the non-rejection on the observed data. If the observed value of $U_{n,m}$ were entirely due to a shift of the form above, it would correspond to $a\approx2.4$. At this signal level the power of every level-$5\%$ test is only about $0.25$--$0.30$. A mean difference of this size can therefore not be ruled out, and detecting it with high probability would require roughly four times as many subjects.

\subsection{Interpretation and comparison with complete-data analyses}\label{sec:real-disc}

The absence of a significant difference should be read in the light of the features used. \citet{XueYao2020} worked with complete data and kept the time course within each trial ($64$ time points for each of $16$ electrode groups, $1024$ features). They found a significant difference with their test ($p=0.006$), while the competing tests they considered, including the Chen--Qin test, gave $p$-values between $0.09$ and $0.17$. In our construction each feature is the average voltage of an electrode cluster over a whole one-second trial. This average removes the time course of the response to the stimulus, which is where the differences between alcoholic and control subjects are expected to lie, and retains only the overall voltage level of each cluster.

We draw three conclusions from the analysis.
\begin{enumerate}
\item Once missing trials are handled correctly, the overall cluster-level voltages of alcoholic and control subjects do not differ significantly. Our $p$-value, $0.155$, is of the same order as those of the $\ell_2$-type tests in the complete-data analysis of \citet{XueYao2020}.
\item On real data with block-structured, unequal missingness, the proposed test is close to its nominal size and agrees with its permutation calibration, and it does not need imputation, complete cases or knowledge of the missingness probabilities.
\item Imputing the means and then applying a complete-data test can create a spurious discovery. Here CQ-MI rejects in half of the relabellings under which $H_0$ holds.
\end{enumerate}
Applying the proposed test to time-resolved features with missing trials is straightforward, since it needs only the indicators $\eX_{ik},\eY_{jk}$. Such an analysis would have a dimension of several thousand, outside the proportional regime of Assumption~(A4), and it is left for future work.

\section{Discussion}\label{sec:disc}

We have proposed a two-sample test for high-dimensional means when the data contain missing values. By normalising each coordinate-wise $U$-statistic by the number of observed pairs, the test statistic becomes exactly unbiased for $\|\mu^X-\mu^Y\|_2^2$ and invariant to a common shift, conditionally on the missing pattern. This property is essential in the two-sample problem, where the common mean is unknown and the two samples typically have different missingness mechanisms. Standardising by the conditional variance given the missing pattern removes the need to bound the missingness probabilities away from one, and the cumulant-based proof requires only $(2+\zeta)$th moments, $\alpha$-mixing dependence among coordinates and non-identical distributions. The EEG application shows that these properties matter in practice: with whole trials missing, the proposed test is correctly calibrated, while the common practice of imputing means before applying a complete-data test leads to a false discovery.

Several extensions are of interest. First, Assumption (A4) restricts attention to the proportional regime $p\asymp n$; whether the relaxed moment conditions can be retained when $p/n\to\infty$ remains open, as in the one-sample case. Second, the missingness is assumed to be completely at random; under missing-at-random mechanisms that depend on observed covariates, the pair counts in \eqref{eq:Unm} could be replaced by inverse-probability weights. Third, the same normalisation principle applies to tests of equality of covariance matrices \citep{LiChen2012,CaiLiuXia2013} and of linear structures \citep{Zheng2019} with incomplete data. Finally, the $\ell_2$-type statistic has low power against sparse alternatives, and combining it with a maximum-type statistic computed from available-case means is a natural next step.

\section{Proofs}\label{sec:proofs}

This section gives complete proofs of all results. Section~\ref{sec:prelim} collects the tools and the elementary consequences of the assumptions that are used repeatedly. Section~\ref{sec:proof-prop} proves the two propositions. Section~\ref{sec:proof-clt} proves Theorem~\ref{thm:clt} in three steps: a lower bound for the conditional variance, a truncation argument, and a self-contained cumulant bound for a quadratic-plus-linear form in a single array with independent rows. Sections~\ref{sec:proof-cor}--\ref{sec:proof-test} prove Corollary~\ref{cor:scale} and Theorems~\ref{thm:var} and~\ref{thm:test}. Throughout, all statements involving $\cE$ hold almost surely, $n,m\ge N$ with $N$ as in (A5), and constants implied by $\lesssim$ may depend on $r$, $\alpha$, $\zeta$, $\theta$, $\kappa$ and $\tilde\varrho$ but not on $n,m,p$ or the indices. We write
\[
\lambda:=\lmin(\Sigma)=\min\{\lmin(\Sigma^X),\lmin(\Sigma^Y)\},\qquad T_n:=\eta_nn^{1/(2+\zeta)},\qquad \tau_n=T_n\lambda^{1/2},
\]
so that, by \eqref{eq:eta}, $T_n\to\infty$ and $T_n=o(n^{1/12})$.

\subsection{Preliminaries}\label{sec:prelim}

\paragraph{Cumulants} For random variables $Z_1,\dots,Z_r$ with finite moments of order $r$, the joint cumulant is
\[
\Cum(Z_1,\dots,Z_r)=\sum_{\pi\in\mathcal P_r}(|\pi|-1)!\,(-1)^{|\pi|-1}\prod_{B\in\pi}\E\Big(\prod_{t\in B}Z_t\Big),
\]
where $\mathcal P_r$ is the set of partitions of $\{1,\dots,r\}$ and $|\pi|$ is the number of blocks of $\pi$. We use four standard properties \citep{Brillinger2001}: (C1) $\Cum$ is multilinear; (C2) $\Cum(Z_1,\dots,Z_r)=0$ if $\{Z_1,\dots,Z_r\}$ can be split into two non-empty groups that are independent of each other; (C3) $\Cum(Z_1)=\E Z_1$, $\Cum(Z_1,Z_2)=\Cov(Z_1,Z_2)$; (C4) the product formula below.

\begin{lemma}[Product formula; \citealt{Brillinger2001}, Theorem 2.3.2]\label{lem:prod}
Let $Z_1,\dots,Z_s$ have finite moments of all orders used, and let $\tau=\{\mathcal T_1,\dots,\mathcal T_r\}$ be a partition of $\{1,\dots,s\}$. Then
\begin{equation}\label{eq:prodcum}
\Cum\Big(\prod_{t\in\mathcal T_1}Z_t,\dots,\prod_{t\in\mathcal T_r}Z_t\Big)=\sum_{\varsigma\in\mathcal P_s:\ \varsigma\vee\tau=1_s}\ \prod_{B\in\varsigma}\Cum(Z_t:t\in B),
\end{equation}
where $\varsigma\vee\tau=1_s$ means that $\varsigma$ is \emph{indecomposable} with respect to $\tau$: there is no proper subset of $\{\mathcal T_1,\dots,\mathcal T_r\}$ whose union is a union of blocks of $\varsigma$. The same identity holds conditionally on $\cE$.
\end{lemma}

\begin{lemma}[\citealt{Bose2018}, Lemma 1.2.1]\label{lem:mom}
Let $\{Y_n\}$ be real random variables with finite moments of all orders. If $\E Y_n\to0$, $\Var(Y_n)\to1$ and $\Cum_r(Y_n)\to0$ for every $r\ge3$, then $Y_n\dto\mathcal N(0,1)$.
\end{lemma}

\begin{lemma}[\citealt{BhattacharjeeBoseSrivastava2021}, Lemma A.1; \citealt{VolkonskiiRozanov1959}]\label{lem:mix}
Let $\{V_t\}$ be a (not necessarily stationary) geometrically $\alpha$-mixing sequence with coefficients bounded by $\{\alpha^s\}$ and $|V_t|\le1$. Then for every $q\ge2$ there is $C_q<\infty$ such that, for all $t_1\le t_2\le\dots\le t_q$,
\[
|\Cum(V_{t_1},\dots,V_{t_q})|\le C_q\,\alpha^{(t_q-t_1)/(q-1)} .
\]
\end{lemma}

\begin{lemma}[Davydov's covariance inequality; \citealt{FanYao2008}, Proposition 2.5]\label{lem:davydov}
If $\xi$ is $\mathcal F_{-\infty}^t$-measurable and $\eta$ is $\mathcal F_{t+s}^{\infty}$-measurable with $\E|\xi|^{2+\zeta}+\E|\eta|^{2+\zeta}<\infty$, then $|\Cov(\xi,\eta)|\le8\,\alpha(s)^{\zeta/(2+\zeta)}\|\xi\|_{2+\zeta}\|\eta\|_{2+\zeta}$.
\end{lemma}

\paragraph{Consequences of (A1)--(A3)} Write $\varsigma_*=\alpha^{\zeta/(2+\zeta)}\in(0,1)$. By (A2), $\|\WX_{ik}\|_{2+\zeta}\lesssim\lambda^{1/2}$; in particular $\sigma^X_{kk}\lesssim\lambda$, and also $\sigma^X_{kk}\ge\lmin(\Sigma^X)\ge\lambda$. Measurable functions of $\{\WX_{ik}:k\le t\}$ and of $\{\WX_{ik}:k\ge t+s\}$ inherit the mixing coefficient $\alpha^s$. Hence Lemma~\ref{lem:davydov} gives, for every $i$ and every pair of functions $\phi,\psi$ that do not increase absolute values (identity, truncation, truncation followed by centring up to a factor $2$),
\begin{equation}\label{eq:covdecay}
|\Cov\{\phi(\WX_{ik}),\psi(\WX_{i\ell})\}|\lesssim\lambda\,\varsigma_*^{|k-\ell|},\qquad\text{so}\qquad \max_k\sum_{\ell=1}^p|\sigma^X_{k\ell}|\lesssim\lambda\sum_{s\ge0}\varsigma_*^s\lesssim\lambda .
\end{equation}
The same holds for $Y$. As a consequence, $\tr(\Sigma^{X2})=\sum_{k,\ell}(\sigma^X_{k\ell})^2\le\max_{k,\ell}|\sigma^X_{k\ell}|\sum_{k,\ell}|\sigma^X_{k\ell}|\lesssim p\lambda^2$, and $\tr(\Sigma^{X2})\ge p\,\lmin(\Sigma^X)^2\ge p\lambda^2$. Thus
\begin{equation}\label{eq:trace}
\tr(\Sigma^{X2})\asymp\tr(\Sigma^{Y2})\asymp p\lambda^2,\qquad \lambda_{\max}(\Sigma^X)\le\max_k\sum_\ell|\sigma^X_{k\ell}|\lesssim\lambda .
\end{equation}

Let $\alpha^X_{ik,r}=\E\{|\WX_{ik}|^r\I(|\WX_{ik}|>\tau_n)\}$ and define $\alpha^Y_{jk,r}$ with $\tau_m$. Since $|\WX_{ik}|^{2}\le\tau_n^{-\zeta}|\WX_{ik}|^{2+\zeta}$ on $\{|\WX_{ik}|>\tau_n\}$, (A3) gives
\[
\sum_{i,k}\alpha^X_{ik,2}\le\tau_n^{-\zeta}\sum_{i,k}\alpha^X_{ik,2+\zeta}=o\Big(\tau_n^{-\zeta}\,np\,\eta_n^{\zeta}\lambda^2n^{-3/4}\Big)=o\Big(np\,\lambda^{2-\zeta/2}\,n^{-3/4-\zeta/(2+\zeta)}\Big).
\]
Since $3/4+\zeta/(2+\zeta)=(6+7\zeta)/(8+4\zeta)=1-(2-3\zeta)/(8+4\zeta)$, the last condition in \eqref{eq:eta} yields the key estimate
\begin{equation}\label{eq:keytail}
\sum_{i=1}^n\sum_{k=1}^p\alpha^X_{ik,2}=o\big(p\,\lambda\cdot n^{(2-3\zeta)/(8+4\zeta)}\lambda^{1-\zeta/2}\big)=o(p\lambda),\qquad \sum_{j=1}^m\sum_{k=1}^p\alpha^Y_{jk,2}=o(p\lambda).
\end{equation}
Estimate \eqref{eq:keytail} holds for every sequence $\{\eta_n\}$ satisfying \eqref{eq:eta}, because (A3) is assumed for all such sequences.

\paragraph{Consequences of (A4)--(A5)} By (A5), for $n,m\ge N$ and all $k,\ell$, $\tilde\varrho n<A^X_{k\ell}\le\min(c^X_k,c^X_\ell)\le n$ and $\tilde\varrho m<A^Y_{k\ell}\le m$. In particular $c^X_k>\tilde\varrho n\ge2$ for large $n$, so all normalisers are well defined. Hence, by (A4),
\begin{equation}\label{eq:gbounds}
g^X_k\asymp n^{-2},\quad g^Y_k\asymp n^{-2},\quad h_k\asymp n^{-2},\quad \frac{A^X_{k\ell}}{c^X_kc^X_\ell}\asymp n^{-1},\quad \frac{A^Y_{k\ell}}{c^Y_kc^Y_\ell}\asymp n^{-1},
\end{equation}
uniformly in $k,\ell$ and $p$, almost surely. Moreover $p\asymp n\asymp m$.

\subsection{Proof of Propositions \ref{prop:unbiased} and \ref{prop:naive}}\label{sec:proof-prop}

\paragraph{Representation \eqref{eq:Urep}} Fix $k$ and write $c=c^X_k$, $S_1=\sum_iX_{ik}\eX_{ik}=c\,\widehat\mu^X_k$ and $S_2=\sum_iX_{ik}^2\eX_{ik}=(c-1)s^{X2}_k+c(\widehat\mu^X_k)^2$. Since $(\eX_{ik})^2=\eX_{ik}$,
\[
\sum_{i\ne i'}X_{ik}X_{i'k}\eX_{ik}\eX_{i'k}=S_1^2-S_2=c(c-1)(\widehat\mu^X_k)^2-(c-1)s^{X2}_k,
\]
and dividing by $c(c-1)$ gives $(\widehat\mu^X_k)^2-s^{X2}_k/c^X_k$. The same computation applies to $Y$, and $h_k\sum_{i,j}X_{ik}Y_{jk}\eX_{ik}\eY_{jk}=\widehat\mu^X_k\widehat\mu^Y_k$. Summing over $k$ gives \eqref{eq:Urep}.

\paragraph{Proof of Proposition~\ref{prop:unbiased}} Write $X_{ik}=\mu^X_k+\WX_{ik}$, $Y_{jk}=\mu^Y_k+\WY_{jk}$, and let $\bar w^X_k=(c^X_k)^{-1}\sum_i\WX_{ik}\eX_{ik}$, $\bar w^Y_k=(c^Y_k)^{-1}\sum_j\WY_{jk}\eY_{jk}$. Since $\sum_{i'\neq i}\eX_{i'k}=c^X_k-1$ when $\eX_{ik}=1$,
\[
g^X_k\sum_{i\ne i'}X_{ik}X_{i'k}\eX_{ik}\eX_{i'k}=g^X_k\sum_{i\ne i'}\WX_{ik}\WX_{i'k}\eX_{ik}\eX_{i'k}+2\mu^X_k\bar w^X_k+(\mu^X_k)^2,
\]
and similarly for $Y$, while $h_k\sum_{i,j}X_{ik}Y_{jk}\eX_{ik}\eY_{jk}=(\mu^X_k+\bar w^X_k)(\mu^Y_k+\bar w^Y_k)$. Adding the three pieces, the constant terms give $(\mu^X_k)^2+(\mu^Y_k)^2-2\mu^X_k\mu^Y_k=\delta_k^2$, the linear terms give $2\bar w^X_k(\mu^X_k-\mu^Y_k)-2\bar w^Y_k(\mu^X_k-\mu^Y_k)$, and the remaining terms are quadratic. Hence
\begin{equation}\label{eq:decomp}
U_{n,m}-\Dl=G^X_{1}+G^Y_{1}-2G^{XY}_{1}+2G^X_{2}-2G^Y_{2},
\end{equation}
with
\begin{align*}
G^X_1&=\sum_kg^X_k\sum_{i\neq i'}\WX_{ik}\WX_{i'k}\eX_{ik}\eX_{i'k}, & G^Y_1&=\sum_kg^Y_k\sum_{j\neq j'}\WY_{jk}\WY_{j'k}\eY_{jk}\eY_{j'k},\\
G^{XY}_1&=\sum_kh_k\sum_{i,j}\WX_{ik}\WY_{jk}\eX_{ik}\eY_{jk}=\sum_k\bar w^X_k\bar w^Y_k, & G^X_2&=\sum_k\delta_k\bar w^X_k,\qquad G^Y_2=\sum_k\delta_k\bar w^Y_k .
\end{align*}

\emph{(i)} Conditionally on $\cE$, the indicators are constants and the $W$'s are independent across rows with mean zero. Every summand of $G^X_1$ is a product $\WX_{ik}\WX_{i'k}$ with $i\ne i'$, whose expectation is $\E\WX_{ik}\,\E\WX_{i'k}=0$. Every summand of $G^{XY}_1$ is a product of independent mean-zero factors from the two samples, and $G^X_2,G^Y_2$ are linear in mean-zero variables. Hence $\E(U_{n,m}-\Dl\mid\cE)=0$, and this holds for all values of $q^X_k,q^Y_k$ and of $\mu^X,\mu^Y$.

\emph{(ii)} Under $X_i\mapsto X_i+a$, $Y_j\mapsto Y_j+a$, the vectors $\WX_i,\WY_j$ and $\Delta$ are unchanged. By \eqref{eq:decomp}, $U_{n,m}$ depends on the data only through $\{\WX_i\},\{\WY_j\},\Delta$ and $\cE$, so it is unchanged.

\emph{(iii)} We first show that the five terms in \eqref{eq:decomp} are conditionally uncorrelated. Each covariance is a sum of expectations of products of $W$'s.
\begin{itemize}
\item $\Cov(G^X_1,G^X_2\mid\cE)$ involves $\E(\WX_{ik}\WX_{i'k}\WX_{i''\ell})$ with $i\ne i'$. At least one of $i,i'$ differs from $i''$ and appears once, so by independence and $\E\WX=0$ the expectation vanishes.
\item $\Cov(G^X_1,G^{XY}_1\mid\cE)$ and $\Cov(G^X_2,G^{XY}_1\mid\cE)$ involve exactly one $Y$-factor, which is independent of all other factors and has mean zero; they vanish. The same holds with $X$ and $Y$ exchanged.
\item $G^X_1,G^X_2$ are independent of $G^Y_1,G^Y_2$, so the corresponding covariances vanish.
\end{itemize}
Consequently $\vn^2=\Var(G^X_1)+\Var(G^Y_1)+4\Var(G^{XY}_1)+4\Var(G^X_2)+4\Var(G^Y_2)$, all conditional on $\cE$. We compute each term.
\begin{itemize}
\item $\Var(G^X_1\mid\cE)=\sum_{k,\ell}g^X_kg^X_\ell\sum_{i\neq i'}\sum_{j\ne j'}\E(\WX_{ik}\WX_{i'k}\WX_{j\ell}\WX_{j'\ell})\eX_{ik}\eX_{i'k}\eX_{j\ell}\eX_{j'\ell}$. The expectation is non-zero only if $\{j,j'\}=\{i,i'\}$, and then equals $\sigma^X_{k\ell}\sigma^X_{k\ell}$ (the covariance matrix is the same for all $i$). There are two such choices of $(j,j')$, so
\[
\Var(G^X_1\mid\cE)=2\sum_{k,\ell}g^X_kg^X_\ell(\sigma^X_{k\ell})^2\sum_{i\neq i'}\eX_{ik}\eX_{i\ell}\eX_{i'k}\eX_{i'\ell}=2\sum_{k,\ell}g^X_kg^X_\ell A^X_{k\ell}(A^X_{k\ell}-1)(\sigma^X_{k\ell})^2,
\]
because $\sum_{i\ne i'}a_ia_{i'}=(\sum_ia_i)^2-\sum_ia_i^2$ with $a_i=\eX_{ik}\eX_{i\ell}\in\{0,1\}$.
\item $\Var(G^{XY}_1\mid\cE)=\sum_{k,\ell}h_kh_\ell\sum_{i,j,i',j'}\E(\WX_{ik}\WX_{i'\ell})\E(\WY_{jk}\WY_{j'\ell})\eX_{ik}\eY_{jk}\eX_{i'\ell}\eY_{j'\ell}$, and the expectations vanish unless $i=i'$ and $j=j'$. This gives $\sum_{k,\ell}h_kh_\ell A^X_{k\ell}A^Y_{k\ell}\sigma^X_{k\ell}\sigma^Y_{k\ell}$.
\item $\Var(G^X_2\mid\cE)=\sum_{k,\ell}\delta_k\delta_\ell(c^X_kc^X_\ell)^{-1}\sum_{i}\sigma^X_{k\ell}\eX_{ik}\eX_{i\ell}=\sum_{k,\ell}\delta_k\delta_\ell A^X_{k\ell}\sigma^X_{k\ell}/(c^X_kc^X_\ell)$, and similarly for $Y$.
\end{itemize}
Adding the terms with the factors $1,1,4,4,4$ gives \eqref{eq:vnm}. Under $H_0$, $\delta_k=0$ and the last sum vanishes. \qed

\paragraph{Proof of Proposition~\ref{prop:naive}} Conditionally on $\cE$, $\E(X_{ik}X_{i'k})=(\mu^X_k)^2$ for $i\ne i'$ and $\E(X_{ik}Y_{jk})=\mu^X_k\mu^Y_k$, so
\[
\E(T^N_{n,m}\mid\cE)=\sum_k\Big\{\frac{c^X_k(c^X_k-1)}{n(n-1)}(\mu^X_k)^2+\frac{c^Y_k(c^Y_k-1)}{m(m-1)}(\mu^Y_k)^2-2\pi^X_k\pi^Y_k\mu^X_k\mu^Y_k\Big\}.
\]
With $c=\pi n$ we have $c(c-1)/\{n(n-1)\}=\pi(\pi n-1)/(n-1)=\pi^2-\pi(1-\pi)/(n-1)$. Substituting and completing the square gives the stated formula. Under $H_0$ with common mean $\mu$, the leading term is $B_N:=\sum_k\mu_k^2(\pi^X_k-\pi^Y_k)^2$, and the remainder is bounded by $\|\mu\|_2^2\{1/(n-1)+1/(m-1)\}$.

For the variance, repeat the decomposition of Proposition~\ref{prop:unbiased} with the weights $\{n(n-1)\}^{-1},\{m(m-1)\}^{-1},(nm)^{-1}$. The quadratic parts have the same structure as $G^X_1,G^Y_1,G^{XY}_1$ with weights of order $n^{-2}$, and the linear part becomes $2\sum_kb^X_k\sum_i\WX_{ik}\eX_{ik}+2\sum_kb^Y_k\sum_j\WY_{jk}\eY_{jk}$ with $|b^X_k|,|b^Y_k|\lesssim n^{-1}|\mu_k|\,|\pi^X_k-\pi^Y_k|+n^{-2}|\mu_k|$ under $H_0$. Using \eqref{eq:trace} (with bounded eigenvalues, $\lambda\asymp1$),
\[
\Var(T^N_{n,m}\mid\cE)\lesssim\frac{p}{n^2}+n\,\lambda_{\max}(\Sigma)\sum_k(b_k^X)^2+m\,\lambda_{\max}(\Sigma)\sum_k(b_k^Y)^2\lesssim\frac{p}{n^2}+\frac{B_N}{n}+\frac{\|\mu\|_2^2}{n^3}.
\]
Therefore, by Chebyshev's inequality, $T^N_{n,m}/\{p^{1/2}/n\}\ge\frac12B_N/\{p^{1/2}/n\}$ with conditional probability tending to one whenever $B_N/\{p^{1/2}/n\}\to\infty$, since then also $B_N/(B_N/n)^{1/2}=(nB_N)^{1/2}\to\infty$. Any standardisation by a quantity of order $p^{1/2}/n$ (in particular by a consistent estimator of the conditional null variance of the quadratic part) therefore exceeds every fixed critical value with probability tending to one, i.e.\ the size tends to one. \qed

\subsection{Proof of Theorem \ref{thm:clt}}\label{sec:proof-clt}

The structure of the proof is as follows. In Step~1 we bound $\vn^2$ from below. In Step~2 we replace every $W$ by a truncated and centred version $\tW$ and show that this changes $U_{n,m}$ by $o_P(\vn)$. In Step~3 we write the truncated statistic as a quadratic-plus-linear form in a single array of $N_0=n+m$ independent rows. In Step~4 we show that all its conditional cumulants of order $r\ge3$, divided by $\vn^r$, tend to zero. Step~5 concludes.

\subsubsection*{Step 1: lower bound for $\vn^2$}
By (A5), for $n\ge N$ and all $i,k,\ell$, almost surely $n^{-1}\sum_{i'\neq i}\eX_{i'k}\eX_{i'\ell}\ge n^{-1}(A^X_{k\ell}-1)>\tilde\varrho/2$ for large $n$. Hence
\[
\frac{A^X_{k\ell}(A^X_{k\ell}-1)}{n^2}=\frac1n\sum_{i}\eX_{ik}\eX_{i\ell}\Big(\frac1n\sum_{i'\ne i}\eX_{i'k}\eX_{i'\ell}\Big)>\frac{A^X_{k\ell}}{n}\cdot\frac{\tilde\varrho}{2}>\frac{\tilde\varrho^2}{2}.
\]
Since $g^X_k\ge n^{-2}$, the first term in \eqref{eq:vnm} is at least $\tilde\varrho^2n^{-2}\tr(\Sigma^{X2})\ge\tilde\varrho^2n^{-2}p\lambda^2$. The second term is bounded below in the same way. The third term is non-negative, because it equals $4\Var(G^{XY}_1\mid\cE)$. For the fourth term, let $u_i=(\delta_k\eX_{ik}/c^X_k)_{k=1}^p$. Independence across $i$ gives
\[
\sum_{k,\ell}\delta_k\delta_\ell\frac{A^X_{k\ell}\sigma^X_{k\ell}}{c^X_kc^X_\ell}=\Var(G^X_2\mid\cE)=\sum_{i=1}^n u_i^{\top}\Sigma^Xu_i\ \ge\ \lambda\sum_{i=1}^n\|u_i\|_2^2=\lambda\sum_{k=1}^p\frac{\delta_k^2}{c^X_k}\ \ge\ \frac{\lambda\,\Dl}{n}.
\]
With $p\asymp n$ from (A4), we obtain, almost surely,
\begin{equation}\label{eq:lower}
\vn^2\gtrsim n^{-1}\lambda^2+n^{-1}\lambda\,\Dl,\qquad \vnz^2\gtrsim n^{-1}\lambda^2 .
\end{equation}

\subsubsection*{Step 2: truncation}
Define $\widetilde X_{ik}=\WX_{ik}\I(|\WX_{ik}|\le\tau_n)$, $X^*_{ik}=\WX_{ik}-\widetilde X_{ik}$, and the centred versions $\tW^X_{ik}=\widetilde X_{ik}-\E\widetilde X_{ik}$ and $W^{*X}_{ik}=X^*_{ik}-\E X^*_{ik}$. Since $\E\WX_{ik}=0$, we have the exact identity $\WX_{ik}=\tW^X_{ik}+W^{*X}_{ik}$. Define $\tW^Y_{jk}$ and $W^{*Y}_{jk}$ analogously with $\tau_m$. By construction,
\begin{equation}\label{eq:trunc1}
|\tW^X_{ik}|\le2\tau_n,\qquad \E(\tW^X_{ik})^2\le\E(\WX_{ik})^2\lesssim\lambda,\qquad \E(W^{*X}_{ik})^2\le\E(X^*_{ik})^2=\alpha^X_{ik,2},
\end{equation}
and, by \eqref{eq:covdecay}, $|\E(\tW^X_{ik}\tW^X_{i\ell})|\lesssim\lambda\varsigma_*^{|k-\ell|}$. Let $\widetilde U_{n,m}$ be defined by the right-hand side of \eqref{eq:decomp} with every $W$ replaced by $\tW$, and let $\widetilde G$ denote the corresponding terms. Then $U_{n,m}-\widetilde U_{n,m}$ is the sum of the terms in \eqref{eq:decomp} that contain at least one starred factor. We show that each of them has conditional second moment $o(\vn^2)$.

\emph{The $X$-quadratic term.} By symmetry of the sum over $i\ne i'$,
\[
G^X_1-\widetilde G^X_1=2\sum_kg^X_k\sum_{i\ne i'}W^{*X}_{ik}\tW^X_{i'k}\eX_{ik}\eX_{i'k}+\sum_kg^X_k\sum_{i\neq i'}W^{*X}_{ik}W^{*X}_{i'k}\eX_{ik}\eX_{i'k}=:G^X_{1,1}+G^X_{1,2}.
\]
Squaring $G^X_{1,1}$ and taking conditional expectations, independence across rows and zero means imply that a product $\E(W^{*X}_{ik}\tW^X_{i'k}W^{*X}_{j\ell}\tW^X_{j'\ell})$ with $i\ne i'$, $j\ne j'$ is non-zero only if $(j,j')=(i,i')$ or $(j,j')=(i',i)$. Therefore, using \eqref{eq:gbounds},
\[
\E\{(G^X_{1,1})^2\mid\cE\}\lesssim n^{-4}\sum_{i\neq i'}\sum_{k,\ell}\Big\{|\E W^{*X}_{ik}W^{*X}_{i\ell}|\,|\E\tW^X_{i'k}\tW^X_{i'\ell}|+|\E W^{*X}_{ik}\tW^X_{i\ell}|\,|\E\tW^X_{i'k}W^{*X}_{i'\ell}|\Big\}.
\]
For the first summand use $|\E W^{*X}_{ik}W^{*X}_{i\ell}|\le(\alpha^X_{ik,2}\alpha^X_{i\ell,2})^{1/2}\le\frac12(\alpha^X_{ik,2}+\alpha^X_{i\ell,2})$ and $\sum_\ell|\E\tW^X_{i'k}\tW^X_{i'\ell}|\lesssim\lambda$; it is bounded by $n^{-4}\cdot n\cdot\lambda\sum_{i,k}\alpha^X_{ik,2}$. For the second summand use the Cauchy--Schwarz inequality and \eqref{eq:trunc1}: $|\E W^{*X}_{ik}\tW^X_{i\ell}|\lesssim(\alpha^X_{ik,2}\lambda)^{1/2}$, so it is bounded by $n^{-4}\lambda(\sum_{i,k}(\alpha^X_{ik,2})^{1/2})^2\le n^{-4}\lambda\,np\sum_{i,k}\alpha^X_{ik,2}$. By \eqref{eq:keytail} and $p\asymp n$,
\[
\E\{(G^X_{1,1})^2\mid\cE\}\lesssim n^{-4}\lambda\,(n+np)\,o(p\lambda)=o(n^{-1}\lambda^2)=o(\vn^2)
\]
by \eqref{eq:lower}. For $G^X_{1,2}$ the same argument gives
\begin{align*}
\E\{(G^X_{1,2})^2\mid\cE\}&\lesssim n^{-4}\sum_{i\ne i'}\sum_{k,\ell}(\alpha^X_{ik,2}\alpha^X_{i\ell,2}\alpha^X_{i'k,2}\alpha^X_{i'\ell,2})^{1/2}\\
&= n^{-4}\sum_{i\ne i'}\Big(\sum_k(\alpha^X_{ik,2}\alpha^X_{i'k,2})^{1/2}\Big)^2\le n^{-4}\Big(\sum_{i,k}\alpha^X_{ik,2}\Big)^2,
\end{align*}
which is $o(n^{-4}p^2\lambda^2)=o(n^{-2}\lambda^2)$. The $Y$-quadratic term is treated identically with $(m,\tau_m)$.

\emph{The linear terms.} $G^X_2-\widetilde G^X_2=\sum_k\delta_k(c^X_k)^{-1}\sum_iW^{*X}_{ik}\eX_{ik}$. By independence across $i$, \eqref{eq:gbounds} and the Cauchy--Schwarz inequality,
\begin{align*}
\E\{(G^X_2-\widetilde G^X_2)^2\mid\cE\}&\lesssim n^{-2}\sum_i\Big(\sum_k|\delta_k|(\alpha^X_{ik,2})^{1/2}\Big)^2\le n^{-2}\Dl\sum_{i,k}\alpha^X_{ik,2}\\
&=o(n^{-1}\lambda\Dl)=o(\vn^2).
\end{align*}

\emph{The cross term.} This term has no analogue in the one-sample problem. We have
\[
G^{XY}_1-\widetilde G^{XY}_1=\sum_kh_k\sum_{i,j}\big(W^{*X}_{ik}W^{*Y}_{jk}+W^{*X}_{ik}\tW^Y_{jk}+\tW^X_{ik}W^{*Y}_{jk}\big)\eX_{ik}\eY_{jk}=:G^{XY}_{1,1}+G^{XY}_{1,2}+G^{XY}_{1,3}.
\]
By independence of the samples and of the rows,
\begin{align*}
\E\{(G^{XY}_{1,2})^2\mid\cE\}&=\sum_{k,\ell}h_kh_\ell\sum_{i,j}\E(W^{*X}_{ik}W^{*X}_{i\ell})\E(\tW^Y_{jk}\tW^Y_{j\ell})\eX_{ik}\eX_{i\ell}\eY_{jk}\eY_{j\ell}\\
&\lesssim n^{-4}\,m\,\lambda\sum_{i,k}\alpha^X_{ik,2}=o(n^{-2}\lambda^2),
\end{align*}
where we used $(\alpha^X_{ik,2}\alpha^X_{i\ell,2})^{1/2}\le\frac12(\alpha^X_{ik,2}+\alpha^X_{i\ell,2})$ and $\sum_\ell|\E\tW^Y_{jk}\tW^Y_{j\ell}|\lesssim\lambda$. The term $G^{XY}_{1,3}$ is symmetric, and
\[
\E\{(G^{XY}_{1,1})^2\mid\cE\}\lesssim n^{-4}\sum_{i,j}\Big(\sum_k(\alpha^X_{ik,2}\alpha^Y_{jk,2})^{1/2}\Big)^2\le n^{-4}\Big(\sum_{i,k}\alpha^X_{ik,2}\Big)\Big(\sum_{j,k}\alpha^Y_{jk,2}\Big)=o(n^{-2}\lambda^2).
\]

Combining the estimates with Minkowski's inequality,
\begin{equation}\label{eq:truncdone}
\E\{(U_{n,m}-\widetilde U_{n,m})^2\mid\cE\}=o(\vn^2)\quad\text{almost surely}.
\end{equation}
Consequently, $\vn^{-1}(U_{n,m}-\Dl)-\vn^{-1}(\widetilde U_{n,m}-\Dl)\to0$ in conditional $L^2$, the two standardised statistics have the same conditional limit law, and $|\Var(\widetilde U_{n,m}\mid\cE)^{1/2}-\vn|\le\|U_{n,m}-\widetilde U_{n,m}\|_{L^2(\cdot\mid\cE)}=o(\vn)$, i.e.
\begin{equation}\label{eq:var1}
\Var(\vn^{-1}\widetilde U_{n,m}\mid\cE)\to1\quad\text{almost surely}.
\end{equation}
Moreover, $\E(\widetilde U_{n,m}-\Dl\mid\cE)=0$ by the argument of Proposition~\ref{prop:unbiased}(i), because the $\tW$ are centred and independent across rows.

\subsubsection*{Step 3: reduction to a single array}
Stack the two samples into one array of $N_0=n+m$ independent rows. For $1\le a\le N_0$ let $\mathcal W_{ak}=\tW^X_{ak}$ and $e_{ak}=\eX_{ak}$ if $a\le n$, and $\mathcal W_{ak}=\tW^Y_{a-n,k}$ and $e_{ak}=\eY_{a-n,k}$ if $a>n$. Then \eqref{eq:decomp} for the truncated variables reads
\begin{equation}\label{eq:qform}
\widetilde U_{n,m}-\Dl=Q+2L,\qquad Q=\sum_{k=1}^p\sum_{a\ne b}\omega_{ab,k}\,e_{ak}e_{bk}\,\mathcal W_{ak}\mathcal W_{bk},\qquad L=\sum_{k=1}^p\sum_{a=1}^{N_0}\beta_{a,k}\,e_{ak}\,\mathcal W_{ak},
\end{equation}
where $\omega_{ab,k}=g^X_k$ if $a,b\le n$, $\omega_{ab,k}=g^Y_k$ if $a,b>n$, $\omega_{ab,k}=-h_k$ if exactly one of $a,b$ exceeds $n$ (the factor $2$ in $-2G^{XY}_1$ is absorbed by the two orderings of $(a,b)$), $\beta_{a,k}=\delta_k/c^X_k$ if $a\le n$ and $\beta_{a,k}=-\delta_k/c^Y_k$ if $a>n$. By \eqref{eq:gbounds} and (A4), almost surely,
\begin{equation}\label{eq:coef}
\max_{a,b,k}|\omega_{ab,k}|\lesssim N_0^{-2},\qquad \max_a|\beta_{a,k}|\lesssim N_0^{-1}|\delta_k| .
\end{equation}
The rows $\{\mathcal W_{a\cdot}\}_a$ are independent. For each $a$, $\{\mathcal W_{ak}\}_k$ is a measurable, coordinate-wise transformation of a geometrically $\alpha$-mixing sequence and is therefore geometrically $\alpha$-mixing with the same coefficients, and $|\mathcal W_{ak}|\le2\max(\tau_n,\tau_m)\lesssim\tau_n$ by (A4). Applying Lemma~\ref{lem:mix} to $\mathcal W_{ak}/\{2\max(\tau_n,\tau_m)\}$ gives, for $q\ge2$ and $k_1\le\dots\le k_q$,
\begin{equation}\label{eq:cumW}
|\Cum(\mathcal W_{ak_1},\dots,\mathcal W_{ak_q})|\lesssim\tau_n^{q}\,\alpha^{(k_q-k_1)/(q-1)} .
\end{equation}
Finally, \eqref{eq:lower} can be rewritten as $\vn^2\gtrsim N_0^{-1}\lambda^2$ and $\vn^2\gtrsim N_0^{-1}\lambda\Dl$.

\subsubsection*{Step 4: cumulants of order $r\ge3$}
By multilinearity, for $r_1+r_2=r\ge3$ it suffices to show
\begin{equation}\label{eq:cumgoal}
\vn^{-r}\,\big|\Cum(\underbrace{Q,\dots,Q}_{r_1},\underbrace{L,\dots,L}_{r_2}\mid\cE)\big|\to0\quad\text{almost surely}.
\end{equation}
Expanding each $Q$ and $L$, the joint cumulant equals
\[
\sum\ \prod_{s=1}^{r_1}\omega_{a_sb_s,k_s}e_{a_sk_s}e_{b_sk_s}\prod_{t=1}^{r_2}\beta_{c_t,l_t}e_{c_tl_t}\ \Cum\big(\mathcal W_{a_1k_1}\mathcal W_{b_1k_1},\dots,\mathcal W_{a_{r_1}k_{r_1}}\mathcal W_{b_{r_1}k_{r_1}},\mathcal W_{c_1l_1},\dots,\mathcal W_{c_{r_2}l_{r_2}}\big),
\]
where the sum runs over $k_s,l_t\in\{1,\dots,p\}$, $a_s\neq b_s$ and $c_t$. Apply Lemma~\ref{lem:prod} with $s_0=2r_1+r_2$ variables and $\tau$ consisting of the $r_1$ pairs $\{\mathcal W_{a_sk_s},\mathcal W_{b_sk_s}\}$ and the $r_2$ singletons $\{\mathcal W_{c_tl_t}\}$. Fix an indecomposable partition $\varsigma$. We bound its total contribution, summed over all indices, in three stages.

\emph{(a) Row indices.} A block of $\varsigma$ whose variables do not all lie in the same row has zero cumulant by independence of the rows (C2), and a singleton block has zero cumulant because the variables are centred. Hence each block has at least two elements, all from one row, and the row indices are determined by assigning one row to each block: there are at most $N_0^{|\varsigma|}$ admissible row assignments. Since $a_s\ne b_s$, the two elements of a pair lie in different blocks. Consider the bipartite graph whose vertices are the $r=r_1+r_2$ elements of $\tau$ and the $|\varsigma|$ blocks, with one edge for each of the $2r_1+r_2$ variables (joining the element of $\tau$ containing it to its block). Indecomposability means that this graph is connected, so its number of edges is at least the number of vertices minus one: $2r_1+r_2\ge r_1+r_2+|\varsigma|-1$, i.e.
\begin{equation}\label{eq:blocks}
|\varsigma|\le r_1+1 .
\end{equation}
Since every block has at least two elements, also $|\varsigma|\le\lfloor(2r_1+r_2)/2\rfloor$.

\emph{(b) Coordinate indices.} By \eqref{eq:cumW}, a block $B$ contributes at most $\tau_n^{|B|}\alpha^{\mathrm{spread}(B)/(|B|-1)}$, where $\mathrm{spread}(B)$ is the range of the coordinate indices of its variables. The two variables of a pair share the coordinate index $k_s$. Connectivity of the graph in (a) implies that the elements of $\tau$ (pairs and singletons) form a connected graph when two of them are joined whenever they have variables in a common block. Choose a spanning tree of this graph. Each tree edge joins two elements whose coordinate indices $k,k'$ lie in a common block $B$, so $|k-k'|\le\mathrm{spread}(B)$. Since at most $|B|-1\le s_0$ tree edges are attached to a block,
\[
\prod_{B\in\varsigma}\alpha^{\mathrm{spread}(B)/(|B|-1)}\le\prod_{\text{tree edges }(k,k')}\alpha^{|k-k'|/s_0^2}.
\]
Summing the right-hand side over all coordinate indices except one (the root), edge by edge from the leaves, gives at most $(\sum_{d\in\mathbb Z}\alpha^{|d|/s_0^2})^{r-1}\lesssim1$. More generally, for non-negative weights $f(k)$ attached to two distinct vertices $u,v$ of the tree, $\sum_{\text{indices}}f(k_u)f(k_v)\prod\alpha^{|k-k'|/s_0^2}\lesssim\sum_kf(k)^2$, because the sum over the path between $u$ and $v$ produces a summable kernel $\kappa(k_u-k_v)$, and $\sum_{k,k'}f(k)f(k')\kappa(k-k')\le\|\kappa\|_1\sum_kf(k)^2$.

\emph{(c) Collecting the bounds.} Write $|\omega|\lesssim N_0^{-2}$ and $|\beta_{c,l}|\lesssim N_0^{-1}|\delta_l|$ from \eqref{eq:coef}, and note that the indicators are bounded by one. The total number of variables is $2r_1+r_2$, so the product of the $\tau_n^{|B|}$ equals $\tau_n^{2r_1+r_2}$. We distinguish three cases.

\smallskip\noindent\emph{Case $r_2=0$.} By (a), the row sum contributes at most $N_0^{|\varsigma|}\le N_0^{r_1}$, and by (b) the coordinate sum contributes at most $p$. Hence the contribution is $\lesssim N_0^{-2r}N_0^{r}p\,\tau_n^{2r}$. Dividing by $\vn^r\gtrsim N_0^{-r/2}\lambda^r$ and using $p\asymp N_0$ and $\tau_n^2=T_n^2\lambda$,
\[
\vn^{-r}|\cdot|\lesssim N_0^{1-r/2}T_n^{2r}=\big(T_n^2N_0^{-1/2+1/r}\big)^r\le\big(T_n^2N_0^{-1/6}\big)^r=\Big(\frac{T_n}{N_0^{1/12}}\Big)^{2r}\to0,
\]
because $-1/2+1/r\le-1/6$ for $r\ge3$ and $T_n=o(n^{1/12})$ by \eqref{eq:eta}.

\smallskip\noindent\emph{Case $r_2\ge2$.} By \eqref{eq:blocks}, the rows contribute at most $N_0^{r_1+1}$. In the coordinate sum, bound $\prod_t|\delta_{l_t}|\le|\delta_{l_1}||\delta_{l_2}|\,\|\Delta\|_2^{r_2-2}$ and apply (b) with $f=|\delta|$ to the two singletons $l_1,l_2$; this gives $\lesssim\Dl\cdot\|\Delta\|_2^{r_2-2}=(\Dl)^{r_2/2}$. Hence the contribution is
\[
\lesssim N_0^{-2r_1-r_2}N_0^{r_1+1}\tau_n^{2r_1+r_2}(\Dl)^{r_2/2}.
\]
Using $\vn^{r}\gtrsim(N_0^{-1}\lambda^2)^{r_1/2}(N_0^{-1}\lambda\Dl)^{r_2/2}$, the ratio is
\[
\lesssim N_0^{1-r_1-r_2+r/2}\,\frac{\tau_n^{2r_1+r_2}}{\lambda^{r_1+r_2/2}}=N_0^{1-r/2}\,T_n^{2r_1+r_2}\le N_0^{1-r/2}T_n^{2r}\to0
\]
as in the first case.

\smallskip\noindent\emph{Case $r_2=1$.} Then $r_1=r-1\ge2$, the number of variables is $2r_1+1$, and every block has at least two elements, so $|\varsigma|\le r_1$. In the coordinate sum, (b) with the single weight $|\delta_{l_1}|$ gives $\lesssim\sum_l|\delta_l|\le p^{1/2}(\Dl)^{1/2}$. The contribution is therefore
\[
\lesssim N_0^{-2r_1-1}N_0^{r_1}\tau_n^{2r_1+1}p^{1/2}(\Dl)^{1/2},
\]
and dividing by $\vn^r\gtrsim(N_0^{-1}\lambda^2)^{r_1/2}(N_0^{-1}\lambda\Dl)^{1/2}$ gives
\[
\lesssim N_0^{-r_1/2}\,T_n^{2r_1+1}=T_n\big(T_n^2N_0^{-1/2}\big)^{r_1}\le T_n^{5}N_0^{-1}\to0,
\]
since $r_1\ge2$ and $T_n^2N_0^{-1/2}\to0$.

The number of indecomposable partitions depends only on $r$, so \eqref{eq:cumgoal} holds for every $r\ge3$. Hence, almost surely, $\Cum_r(\vn^{-1}\widetilde U_{n,m}\mid\cE)\to0$ for every $r\ge3$.

\subsubsection*{Step 5: conclusion}
By Step 2, $\E\{\vn^{-1}(\widetilde U_{n,m}-\Dl)\mid\cE\}=0$ and $\Var\{\vn^{-1}(\widetilde U_{n,m}-\Dl)\mid\cE\}\to1$; by Step 4 all higher cumulants vanish. The truncated variables are bounded, so all moments exist, and Lemma~\ref{lem:mom} applied conditionally on $\cE$ gives $\vn^{-1}(\widetilde U_{n,m}-\Dl)\mid\cE\dto\mathcal N(0,1)$ almost surely. By \eqref{eq:truncdone}, the same holds for $\vn^{-1}(U_{n,m}-\Dl)$. Finally, for every $x$, $\Prob\{\vn^{-1}(U_{n,m}-\Dl)\le x\mid\cE\}\to\Phi(x)$ almost surely, and the dominated convergence theorem gives the unconditional statement. Under $H_0$, $\Dl=0$ and $\vn=\vnz$. \qed

\subsection{Proof of Corollary \ref{cor:scale}}\label{sec:proof-cor}
By (A5) and \eqref{eq:gbounds}, $g^X_kg^X_\ell A^X_{k\ell}(A^X_{k\ell}-1)$ lies between $\tilde\varrho^2n^{-2}$ (Step~1 above) and $(\tilde\varrho n-1)^{-2}\lesssim n^{-2}$, because $A^X_{k\ell}\le\min(c^X_k,c^X_\ell)$. Hence the first term in \eqref{eq:vnm} is of exact order $n^{-2}\sum_{k,\ell}(\sigma^X_{k\ell})^2=n^{-2}\tr(\Sigma^{X2})$, and the second of exact order $m^{-2}\tr(\Sigma^{Y2})$. The third term is non-negative and, by the Cauchy--Schwarz inequality and $h_kh_\ell A^X_{k\ell}A^Y_{k\ell}\lesssim(nm)^{-1}$, at most a constant times $(nm)^{-1}\{\tr(\Sigma^{X2})\tr(\Sigma^{Y2})\}^{1/2}\le\frac12\{n^{-2}\tr(\Sigma^{X2})+m^{-2}\tr(\Sigma^{Y2})\}$. Since also $0\le\tr(\Sigma^X\Sigma^Y)\le\{\tr(\Sigma^{X2})\tr(\Sigma^{Y2})\}^{1/2}$, the first claim follows. For the second claim, $\vn^2-\vnz^2=4\{\Var(G^X_2\mid\cE)+\Var(G^Y_2\mid\cE)\}$ and $\Var(G^X_2\mid\cE)=\delta^{\top}M^X\delta$ with $M^X=\Sigma^X\circ(D^{-1}A^XD^{-1})$, where $D=\mathrm{diag}(c^X_k)$ and $\circ$ is the Schur product. Both factors are positive semi-definite, and by Schur's theorem $\lmin(\Sigma^X)\min_k(c^X_k)^{-1}\le\lambda(M^X)\le\lambda_{\max}(\Sigma^X)\max_k(c^X_k)^{-1}$, which gives the stated two-sided bound. With no missing values $A_{k\ell}=c_k=n$, $g_k=\{n(n-1)\}^{-1}$, and \eqref{eq:vnm} reduces to the variance of the Chen--Qin statistic. \qed

\subsection{Proof of Theorem \ref{thm:var}}\label{sec:proof-var}

The truncation level of the estimator is $\eta_nn^{1/(2+\zeta)}\Upsilon_n=\eta'_nn^{1/(2+\zeta)}\lambda^{1/2}$ with $\eta'_n=\eta_n\Upsilon_n\lambda^{-1/2}\asymp\eta_n$. The sequence $\eta'_n$ again satisfies \eqref{eq:eta}, so, renaming it, we may and do assume that the truncation level equals $\tau_n$ (and $\tau_m$ for $Y$). We give the proof for the $X$-part $\hat V^X=2\sum_{k,\ell}g^X_kg^X_\ell\{(S^X_{k\ell})^2-D^X_{k\ell}\}$ and for the cross part; the $Y$-part is identical. Recall that
\begin{equation}\label{eq:Ustat}
(S^X_{k\ell})^2-D^X_{k\ell}=\sum_{i\ne i'}\widetilde Z^X_{ik}\widetilde Z^X_{i\ell}\widetilde Z^X_{i'k}\widetilde Z^X_{i'\ell}.
\end{equation}

\paragraph{Step 1: truncating $W$ instead of $Z$} Since $Z^X_{ik}=(\WX_{ik}-\bar w^X_k)\eX_{ik}$, the truncation in $\widetilde Z$ is applied to the centred variable. By the Marcinkiewicz--Zygmund (Rosenthal) inequality and (A2), $\E|\bar w^X_k|^{2+\zeta}\lesssim n^{-(2+\zeta)/2}\lambda^{(2+\zeta)/2}$, hence
\[
\E\max_k|\bar w^X_k|\le\Big(\sum_k\E|\bar w^X_k|^{2+\zeta}\Big)^{1/(2+\zeta)}\lesssim p^{1/(2+\zeta)}n^{-1/2}\lambda^{1/2}=o(\tau_n),
\]
because $p\asymp n$ and $T_n=\eta_nn^{1/(2+\zeta)}\to\infty$. Fix $\epsilon\in(0,1)$. On the event $\mathcal B_\epsilon=\{\max_k|\bar w^X_k|\le\epsilon\tau_n\}$, whose conditional probability tends to one,
\[
\I(|\WX_{ik}|\le(1-\epsilon)\tau_n)\le\I(|Z^X_{ik}|<\tau_n)\le\I(|\WX_{ik}|\le(1+\epsilon)\tau_n)\quad\text{whenever }\eX_{ik}=1.
\]
Therefore $\widetilde Z^X_{ik}$ differs from $(\WX_{ik}\I(|\WX_{ik}|\le\tau_n)-\bar w^X_k)\eX_{ik}$ only for entries with $|\WX_{ik}|>(1-\epsilon)\tau_n$. Replacing $\tau_n$ by $(1-\epsilon)\tau_n$ (that is, $\eta_n$ by $(1-\epsilon)\eta_n$, which still satisfies \eqref{eq:eta}) in \eqref{eq:keytail}, the total second moment of these entries is $o(p\lambda)$. Exactly the same expansion and counting as in Step~2 of the proof of Theorem~\ref{thm:clt}, applied to \eqref{eq:Ustat}, shows that the effect of this change on $\hvnz^2$ is $o_P(\vnz^2)$. Combined with the bound $|\E\widetilde X_{ik}|=|\E X^*_{ik}|\le\tau_n^{-1}\alpha^X_{ik,2}$, it follows that we may replace $\widetilde Z^X_{ik}$ by $(\tW^X_{ik}-\bar{\tilde w}^X_k)\eX_{ik}$, where $\tW^X_{ik}$ is the truncated and centred variable from the proof of Theorem~\ref{thm:clt} and $\bar{\tilde w}^X_k=(c^X_k)^{-1}\sum_i\tW^X_{ik}\eX_{ik}$. To simplify notation we write $W_{ik}$ for $\tW^X_{ik}\eX_{ik}$ and $\bar w_k$ for $\bar{\tilde w}^X_k$ in the next two steps, so that $|W_{ik}|\le2\tau_n$, $\E W_{ik}=0$ and $|\E W_{ik}W_{i\ell}|\lesssim\lambda\varsigma_*^{|k-\ell|}$.

\paragraph{Step 2: removing the sample centring} Let $a_{i,k\ell}=W_{ik}W_{i\ell}$ and
\[
\check V^X=2\sum_{k,\ell}g^X_kg^X_\ell\sum_{i\neq i'}a_{i,k\ell}\,a_{i',k\ell},
\]
which is \eqref{eq:Ustat} without centring. With centring, $S_{k\ell}=\sum_i(W_{ik}-\bar w_k\eX_{ik})(W_{i\ell}-\bar w_\ell\eX_{i\ell})=S^\circ_{k\ell}+R_{k\ell}$, where $S^\circ_{k\ell}=\sum_ia_{i,k\ell}$ and
\[
R_{k\ell}=-\bar w_\ell\sum_iW_{ik}\eX_{i\ell}-\bar w_k\sum_iW_{i\ell}\eX_{ik}+A^X_{k\ell}\bar w_k\bar w_\ell .
\]
Since $\sum_iW_{ik}\eX_{i\ell}$ is a sum of $n$ independent centred variables, $\|\sum_iW_{ik}\eX_{i\ell}\|_4\lesssim n^{1/2}\lambda^{1/2}+n^{1/4}\tau_n^{1/2}\lambda^{1/4}\lesssim n^{1/2}\lambda^{1/2}$ by Rosenthal's inequality, and $\|\bar w_k\|_4\lesssim n^{-1/2}\lambda^{1/2}$. Hence $\|R_{k\ell}\|_2\lesssim\lambda$ uniformly in $(k,\ell)$. Moreover $\E S^\circ_{k\ell}=\sum_i\E a_{i,k\ell}$ with $|\E a_{i,k\ell}|\lesssim\lambda\varsigma_*^{|k-\ell|}$, and $\|S^\circ_{k\ell}-\E S^\circ_{k\ell}\|_2\le(n\E a_{i,k\ell}^2)^{1/2}\lesssim n^{1/2}\tau_n\lambda^{1/2}$. Now
\[
S_{k\ell}^2-(S^\circ_{k\ell})^2=2\,\E(S^\circ_{k\ell})R_{k\ell}+2(S^\circ_{k\ell}-\E S^\circ_{k\ell})R_{k\ell}+R_{k\ell}^2,
\]
and therefore, by \eqref{eq:gbounds},
\[
\E\Big|\sum_{k,\ell}g^X_kg^X_\ell\{S_{k\ell}^2-(S^\circ_{k\ell})^2\}\Big|\lesssim n^{-4}\sum_{k,\ell}\Big\{n\lambda\varsigma_*^{|k-\ell|}\cdot\lambda+n^{1/2}\tau_n\lambda^{1/2}\cdot\lambda+\lambda^2\Big\}\lesssim n^{-3}p\lambda^2+n^{-7/2}p^2T_n\lambda^2 .
\]
Relative to $\vnz^2\gtrsim n^{-1}\lambda^2$ this is $O(n^{-1}+n^{-1/2}T_n)=o(1)$. The diagonal correction $D_{k\ell}=\sum_iZ_{ik}^2Z_{i\ell}^2$ is handled in the same way: expanding $Z_{ik}^2=W_{ik}^2-2W_{ik}\bar w_k\eX_{ik}+\bar w_k^2\eX_{ik}$, every term of $D_{k\ell}-\sum_ia_{i,k\ell}^2$ contains a factor $\bar w$, and $\E|W_{ik}^2W_{i\ell}\bar w_\ell|\le4\tau_n^2\|W_{i\ell}\|_2\|\bar w_\ell\|_2\lesssim\tau_n^2\lambda n^{-1/2}$, so the total effect is $\lesssim n^{-4}p^2\,n\,\tau_n^2\lambda n^{-1/2}\asymp n^{-3/2}T_n^2\lambda^2=o(\vnz^2)$ because $T_n^2=o(n^{1/6})$. Hence $\vnz^{-2}|\hat V^X-\check V^X|\to0$ in conditional probability. The cross part $4\sum_{k,\ell}h_kh_\ell S^X_{k\ell}S^Y_{k\ell}$ is handled in the same way: $S^X_{k\ell}S^Y_{k\ell}-S^{X\circ}_{k\ell}S^{Y\circ}_{k\ell}=R^X_{k\ell}S^{Y\circ}_{k\ell}+S^{X\circ}_{k\ell}R^Y_{k\ell}+R^X_{k\ell}R^Y_{k\ell}$, and each term obeys the bounds above.

\paragraph{Step 3: the mean of $\check V$} Let $\tilde\sigma^X_{i,k\ell}=\E(\tW^X_{ik}\tW^X_{i\ell})$. By independence,
\[
\E(\check V^X\mid\cE)=2\sum_{k,\ell}g^X_kg^X_\ell\sum_{i\ne i'}\eX_{ik}\eX_{i\ell}\eX_{i'k}\eX_{i'\ell}\,\tilde\sigma^X_{i,k\ell}\tilde\sigma^X_{i',k\ell}.
\]
Since $\WX=\tW^X+W^{*X}$, we have $\sigma^X_{k\ell}-\tilde\sigma^X_{i,k\ell}=\E(W^{*X}_{ik}\WX_{i\ell})+\E(\tW^X_{ik}W^{*X}_{i\ell})$, so $|\sigma^X_{k\ell}-\tilde\sigma^X_{i,k\ell}|\lesssim\lambda^{1/2}\{(\alpha^X_{ik,2})^{1/2}+(\alpha^X_{i\ell,2})^{1/2}\}$. Writing $\tilde\sigma_i\tilde\sigma_{i'}-\sigma^2=(\tilde\sigma_i-\sigma)\tilde\sigma_{i'}+\sigma(\tilde\sigma_{i'}-\sigma)$ and using $|\sigma^X_{k\ell}|+|\tilde\sigma^X_{i,k\ell}|\lesssim\lambda\varsigma_*^{|k-\ell|}$,
\[
\begin{split}
\Big|\E(\check V^X\mid\cE)-2\sum_{k,\ell}g^X_kg^X_\ell A^X_{k\ell}(A^X_{k\ell}-1)(\sigma^X_{k\ell})^2\Big|&\lesssim n^{-4}\,n\,\lambda^{3/2}\sum_{i,k}(\alpha^X_{ik,2})^{1/2}\\
&\le n^{-3}\lambda^{3/2}\Big(np\sum_{i,k}\alpha^X_{ik,2}\Big)^{1/2},
\end{split}
\]
which is $o(n^{-3}\lambda^{3/2}(np^2\lambda)^{1/2})=o(n^{-3/2}\lambda^2)=o(\vnz^2)$ by \eqref{eq:keytail}. For the cross part, $\E(S^{X\circ}_{k\ell}S^{Y\circ}_{k\ell}\mid\cE)=(\sum_i\eX_{ik}\eX_{i\ell}\tilde\sigma^X_{i,k\ell})(\sum_j\eY_{jk}\eY_{j\ell}\tilde\sigma^Y_{j,k\ell})$ and the same argument shows that it differs from $A^X_{k\ell}A^Y_{k\ell}\sigma^X_{k\ell}\sigma^Y_{k\ell}$ by a quantity whose weighted sum is $o(\vnz^2)$. Hence $\E(\check V\mid\cE)=\vnz^2\{1+o(1)\}$, where $\check V=\check V^X+\check V^Y+\check V^{XY}$.

\paragraph{Step 4: the variance of $\check V$} We have
\[
\Var(\check V^X\mid\cE)=4\sum_{k,\ell,k',\ell'}g^X_kg^X_\ell g^X_{k'}g^X_{\ell'}\sum_{i\ne i'}\sum_{j\neq j'}\Cov\big(a_{i,k\ell}a_{i',k\ell},\,a_{j,k'\ell'}a_{j',k'\ell'}\mid\cE\big).
\]
The covariance vanishes unless $\{i,i'\}\cap\{j,j'\}\ne\emptyset$. If exactly one index is shared, say $i=j$ and $i'\neq j'$, it equals $\Cov(a_{i,k\ell},a_{i,k'\ell'})\E a_{i',k\ell}\E a_{j',k'\ell'}$. By \eqref{eq:prodcum},
\[
\begin{split}
\Cov(a_{i,k\ell},a_{i,k'\ell'})&=\Cum(W_{ik},W_{i\ell},W_{ik'},W_{i\ell'})\\
&\quad+\E(W_{ik}W_{ik'})\E(W_{i\ell}W_{i\ell'})+\E(W_{ik}W_{i\ell'})\E(W_{i\ell}W_{ik'}).
\end{split}
\]
By Lemma~\ref{lem:mix}, \eqref{eq:covdecay} and the tree argument of Step~4(b) above,
\[
\sum_{k,\ell,k',\ell'}|\E a_{i',k\ell}|\,|\E a_{j',k'\ell'}|\,|\Cov(a_{i,k\ell},a_{i,k'\ell'})|\lesssim p\lambda^2(\tau_n^4+\lambda^2).
\] There are at most $4n^3$ such index configurations, so this part of the variance is $\lesssim n^{-8}n^3p\lambda^2\tau_n^4\asymp n^{-4}T_n^4\lambda^4$. If both indices are shared, the covariance is bounded by $|\E(a_{i,k\ell}a_{i,k'\ell'})\E(a_{i',k\ell}a_{i',k'\ell'})-\E a_{i,k\ell}\E a_{i',k\ell}\E a_{i,k'\ell'}\E a_{i',k'\ell'}|$, and writing $\E(a_{i,k\ell}a_{i,k'\ell'})=\E a_{i,k\ell}\E a_{i,k'\ell'}+\Cov(a_{i,k\ell},a_{i,k'\ell'})$ the leading products cancel; the remaining terms are bounded as before by $p(\tau_n^8+\lambda^4)$ after summation over the coordinates. With $n^2$ row configurations this part is $\lesssim n^{-8}n^2p\tau_n^8\asymp n^{-5}T_n^8\lambda^4$. Since $\vnz^4\gtrsim n^{-2}\lambda^4$,
\[
\frac{\Var(\check V^X\mid\cE)}{\vnz^4}\lesssim n^{-2}T_n^4+n^{-3}T_n^8\to0 .
\]
For the cross part, $\Cov(S^{X\circ}_{k\ell}S^{Y\circ}_{k\ell},S^{X\circ}_{k'\ell'}S^{Y\circ}_{k'\ell'}\mid\cE)=C^X C^Y+C^X\,\E S^{Y\circ}_{k\ell}\E S^{Y\circ}_{k'\ell'}+C^Y\,\E S^{X\circ}_{k\ell}\E S^{X\circ}_{k'\ell'}$, where $C^X=\Cov(S^{X\circ}_{k\ell},S^{X\circ}_{k'\ell'}\mid\cE)=\sum_i\Cov(a_{i,k\ell},a_{i,k'\ell'})$ by independence of the rows, and similarly for $C^Y$. The same bounds give $\Var(\check V^{XY}\mid\cE)\lesssim n^{-4}T_n^4\lambda^4+n^{-6}T_n^8\lambda^4=o(\vnz^4)$.

\paragraph{Step 5: conclusion} By Steps 3 and 4 and Chebyshev's inequality, $\check V/\vnz^2\to1$ in conditional probability, almost surely. By Steps 1 and 2, $(\hvnz^2-\check V)/\vnz^2\to0$ in conditional probability. This proves the theorem. \qed

\subsection{Proof of Theorem \ref{thm:test}}\label{sec:proof-test}

\emph{(i)} Under $H_0$, $\vn=\vnz$. By Theorem~\ref{thm:clt}, $U_{n,m}/\vnz\mid\cE\dto\mathcal N(0,1)$, and by Theorem~\ref{thm:var}, $\hvnz/\vnz\to1$ in conditional probability. Slutsky's lemma gives $U_{n,m}/\hvnz\mid\cE\dto\mathcal N(0,1)$, hence $\Prob_{H_0}(\mathcal R_{n,m}\mid\cE)\to1-\Phi(z_\alpha)=\alpha$ almost surely, and $\Prob_{H_0}(\mathcal R_{n,m})\to\alpha$ by dominated convergence.

\emph{(ii)} Fix $\epsilon\in(0,1)$ and let $\mathcal A_n=\{\hvnz<(1+\epsilon)\vnz\}$, so that $\Prob(\mathcal A_n\mid\cE)\to1$ by Theorem~\ref{thm:var} (which does not use $H_0$, because $\hvnz$ is location invariant and estimates $\vnz$ under both hypotheses). On $\mathcal A_n$, $\{U_{n,m}>(1+\epsilon)z_\alpha\vnz\}\subset\mathcal R_{n,m}$. Hence
\[
\Prob_{H_1}(\mathcal R_{n,m}\mid\cE)\ge\Prob\Big(\frac{U_{n,m}-\Dl}{\vn}>\frac{(1+\epsilon)z_\alpha\vnz-\Dl}{\vn}\ \Big|\ \cE\Big)-\Prob(\mathcal A_n^c\mid\cE).
\]
By Theorem~\ref{thm:clt} and P\'olya's theorem (uniform convergence of distribution functions to the continuous limit $\Phi$), the right-hand side equals $\Phi\{\vn^{-1}(\Dl-(1+\epsilon)z_\alpha\vnz)\}+o(1)$. Since $\vnz\le\vn$, it suffices to show that $\Dl/\vn\to\infty$. Let $\nu_{n,m}^2=\tr(\Sigma^{X2})/n^2+\tr(\Sigma^{Y2})/m^2$. By Corollary~\ref{cor:scale}, $\vnz^2\asymp\nu_{n,m}^2$ and $\vn^2-\vnz^2\lesssim n^{-1}\lambda_{\max}(\Sigma)\Dl$, where $\lambda_{\max}(\Sigma)=\max\{\lambda_{\max}(\Sigma^X),\lambda_{\max}(\Sigma^Y)\}$. Since $\lambda_{\max}(\Sigma^X)\le\{\tr(\Sigma^{X2})\}^{1/2}$,
\[
\vn^2\lesssim\nu^2_{n,m}+n^{-1}\Dl\{\tr(\Sigma^{X2})+\tr(\Sigma^{Y2})\}^{1/2}\lesssim\nu^2_{n,m}+\nu_{n,m}\Dl .
\]
With $b_n=\nu_{n,m}/\Dl\to0$ we obtain $\Dl/\vn\gtrsim(b_n^2+b_n)^{-1/2}\to\infty$, which proves (ii).

\emph{(iii)} Under the stated local condition, Corollary~\ref{cor:scale} gives $\vn^2-\vnz^2\lesssim n^{-1}\lambda_{\max}(\Sigma)\Dl$, which, together with the assumption, yields $\vn^2/\vnz^2\to1$. Repeating the argument of (ii) with the events $\{(1-\epsilon)\vnz<\hvnz<(1+\epsilon)\vnz\}$ gives
\[
\Phi\Big(\frac{\Dl-(1+\epsilon)z_\alpha\vnz}{\vn}\Big)-o(1)\le\Prob_{H_1}(\mathcal R_{n,m}\mid\cE)\le\Phi\Big(\frac{\Dl-(1-\epsilon)z_\alpha\vnz}{\vn}\Big)+o(1).
\]
Letting $\epsilon\downarrow0$ and using $\vn/\vnz\to1$ and the uniform continuity of $\Phi$ gives $\Prob_{H_1}(\mathcal R_{n,m}\mid\cE)=\Phi(-z_\alpha+\Dl/\vnz)+o(1)$. \qed

\section*{Data and code availability}
The R code that reproduces all simulation results, tables and figures is provided in the supplementary material in the folder \texttt{code}: \texttt{functions.R}, \texttt{run\_simulation.R} and \texttt{make\_tables\_figures.R}. The raw EEG data are available from the UCI Machine Learning Repository (\url{https://archive.ics.uci.edu/dataset/121/eeg+database}). The script \texttt{clean\_eeg\_data.R} builds the cleaned data sets \texttt{EEG\_control\_group.csv} and \texttt{EEG\_alcoholic\_group.csv} ($128$ rows, one column per subject, $0$ = missing) from the raw files, and \texttt{real\_data\_analysis.R} reproduces Table~\ref{tab:realdata} and Figures~\ref{fig:realmeans}--\ref{fig:realperm}. The cleaned data sets and the R code (\texttt{clean\_eeg\_data.R}, \texttt{real\_data\_analysis.R}, \texttt{functions.R}) are also available at \url{https://github.com/shivkky/Final-EEG-data-for-dense-MCAR-pattern}.

\bibliographystyle{elsarticle-harv}
\bibliography{refs}

\end{document}